\documentclass[letterpaper,11pt]{article}
\input{preamble}

\title{Polylogarithmic Shortest Path Decompositions \\ for Minor-free Graphs in Near-linear Time}

\author{
    Michał Włodarczyk\footnote{Supported by Polish National Science Centre SONATA-19 grant number 2023/51/D/ST6/00155.} \\
	{\small University of Warsaw} \\
	{\small m.wlodarczyk@mimuw.edu.pl }
}
\date{}

\begin{document}
\pagenumbering{roman}
\maketitle

\begin{abstract}
Abraham and Gavoille (PODC '06) proved that an $n$-vertex graph that excludes the clique $K_h$ as a minor can be decomposed by recursively removing a shortest path from each connected component so that the recursion depth is {$\Oh_h(\log n)$}. 
They also showed how to algorithmically construct such a ``shortest path decomposition'' by processing a structural decomposition of a minor-free graph
in polynomial time.


Chang and Conroy (FOCS '25) asked for a more efficient construction, which so far has been only known on graphs of bounded genus.
 In this work we show that, for an $n$-vertex $K_h$-minor-free graph, its shortest path decomposition of depth \[h^\Oc\cdot\log^7 n\] 
can be constructed in time 
\[2^{h^\Oc}\cdot n\log^\Oc n.\]

While the correctness proof relies on the 
Graph Minor Structure Theorem, our algorithm does not need access to the structural decomposition.
Our construction works not only with shortest paths but with  ancestor-descendant paths from any family of spanning trees.

Our decomposition algorithm allows us to lift several results from planar graphs and digraphs to every class with excluded minor $K_h$.
These include:
\begin{enumerate}
    \item $(1+\eps)$-approximate distance oracle with near-linear preprocessing time and polylogarithmic query time, 
    \item directed reachability oracle with near-linear preprocessing time and polylogarithmic query time,
    \item dynamic data structure for maintaining directed reachability with query/update time $\Ot_h(n^{2/3})$.
\end{enumerate}

As a stepping stone, we develop an efficient procedure for detecting apices of a $k$-near-embeddable graph with low diameter and large treewidth.
It is based on a protocol for the so-called secret-guessing game with $k$ secrets by Razborov (Internet Mathematics '05).
This surprising connection has been discovered with the help of an LLM.

\end{abstract}

\newpage
{
\hypersetup{linkcolor=black}
\tableofcontents
}
\newpage
\pagenumbering{arabic}

\section{Introduction}

Lipton and Tarjan~\cite{LiptonTarjan79} proved that in
every planar graph $G$ one can find two shortest paths whose union forms a balanced separator.
Specifically, each connected component obtained after removal of the vertices from these paths has at most $\frac 2 3 \cdot |V(G)|$ vertices.
This is a crucial lemma used in their proof of the planar square-root separator theorem.
More generally, one can build a balanced separator with two ancestor-descendant paths from any fixed spanning tree. 
This fact turned out later to be useful in many other contexts, summarized in the first two columns of \cref{tab:applications}.

\renewcommand{\arraystretch}{1.6}
\newcolumntype{C}[1]{>{\centering\arraybackslash}p{#1}}

\begin{table}[h]
\centering
\footnotesize
\begin{tabular}{|C{5.6cm}|C{5cm}|C{4.3cm}|}
\hline
\rowcolor{Azure2}
area & planar & minor-free \\ \hline
 {\makecell{approximate distance oracles}}  &\cite{klein2002preprocessing, thorup2004compact, Wulff16, chan2019faster, Hung21} & \cite{Abraham06, kawarabayashi2011linear} \\ 
 \hline
 {\makecell{distance approximating minors}}  & \cite{cheung16} & \cite{Chang25} \\
\hline
graph diameter estimation & \cite{weimann2015approximating, chan2019faster, LiP19, chang2022almost} & \\
 \hline
 {\makecell{dynamic data structures}}  &\cite{abraham2012fully, Lacki15, our} &  \\ 
\hline
  reachability emulators and spanners  & \cite{goranci2020improved} & \cite{Bhattacharyya12} \\
 \hline
  metric spanners and tree covers & \cite{Gupta05, harpeled23, Bhore25} & \cite{Le20, Bartal22, filtser2026light} \\
 \hline
 metric embeddings & \cite{Filtser24face} & \cite{Cohen20, FiltserL22, AbrahamFGN22} \\
 \hline
 metric decompositions & & \cite{Busch12, busch2014sparse, kamma2017metric, Filtser24} \\
 \hline
 nearest neighbor search & \cite{AbrahamCKW15, laish2019efficient} & \cite{Filtser23} \\
 \hline
 clustering & \cite{Eisenstat14} & \cite{Braverman21, cohen2021new} \\
 \hline
\end{tabular}
\caption{A non-exhaustive list of applications of 
shortest path separators and ancestor-descendant path separators, divided into rough categories.
We omit results that are indirect applications and rely on square-root separators or the local treewidth property.
In the column ``planar'' we gathered works that utilize the Lipton-Tarjan construction for planar graphs.
In the column ``minor-free'' we list results concerning general minor-free graph classes.
Some of the articles from the last column include separate results for planar graphs as well. 
} \label{tab:applications}
\end{table}

A similar argument implies that planar graphs of bounded hop-diameter have bounded treewidth. This so-called \coldef{local treewidth property} has particularly elegant applications in approximation algorithms~\cite{Baker94, eppstein2000diameter, Demaine08}.
However, it does not extend beyond graph classes excluding an \coldef{apex graph}\footnote{A graph $G$ is called an {\em apex graph} if it contains a vertex $v$ for which $G-v$ is planar.} as a minor. 
Note that already the class of $K_6$-minor-free graphs contains all apex graphs. 
Fortunately, as we will shortly explain, the Lipton-Tarjan construction has a far-reaching generalization that fills this gap.

\begin{figure}[h]
    \centering
    \includegraphics[width=0.8\textwidth]{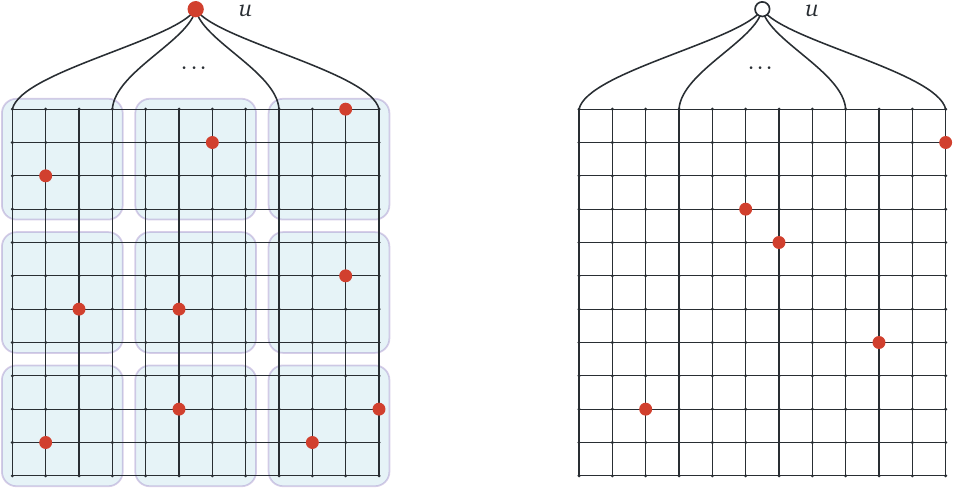}
    \caption{Illustration to the proof of \Cref{lean:vc-rooted-free}.
    We consider an $(X,\ell)$-tw-rooted minor model of $J = \agrid{4p\ell}$.
    The vertex $u$ is adjacent to every other vertex in $J$.
    The vertices in $\piback(X)$ are marked red.
    In the first case the apex vertex $u$ belongs to $\piback(X)$.
    Each subgrid must contain at least one red vertex because $\tw(J - \piback(X)) \le \ell$. This implies that $\agrid{p}$ appears as an $X$-rooted minor in $G$.
    In the second case $u \not \in \piback(X)$.
    Since $X$ is $p$-adhesive, the vertex $u$ has at most $p$ neighbors in $\piback(X)$.
    This means that the bulk of the grid must lie outside $\piback(X)$.
    }
    \label{fig:vc-rooted-free}
\end{figure}

At first glance, the idea of building a balanced separator out of shortest paths is also doomed to fail on apex graphs.
A simple example is the $k \times k$-grid with one apex $u$ adjacent to every other vertex (see \Cref{fig:vc-rooted-free}).
Every shortest path in this graph visits at most three vertices and so one needs $\Omega(k)$ of them to build
a balanced separator \cite[Theorem 6]{Abraham06}.

One can mitigate this by relaxing the separator specification.
Consider a sequence of paths $P_1,P_2,P_3,$ $\dots,P_\ell$ such that $P_1$ is a shortest path in graph $G$, $P_2$ is a shortest path in $G - V(P_1)$, $P_3$ is a shortest path in  $G - V(P_1 \cup P_2)$, and so on.
Observe that shortest paths in a subgraph  may be much longer than the ones in the original graph.
If we can build a balanced separator with such a sequence of $\ell$ paths, we call the graph \coldef{$\ell$-path separable}~\cite{diot2010path}.
In particular, every apex graph is 3-path separable: one can first remove the apex (forming a singleton path) and obtain a 2-path separable planar graph.

\begin{figure}[h]
    \centering
    \includegraphics[width=\textwidth]{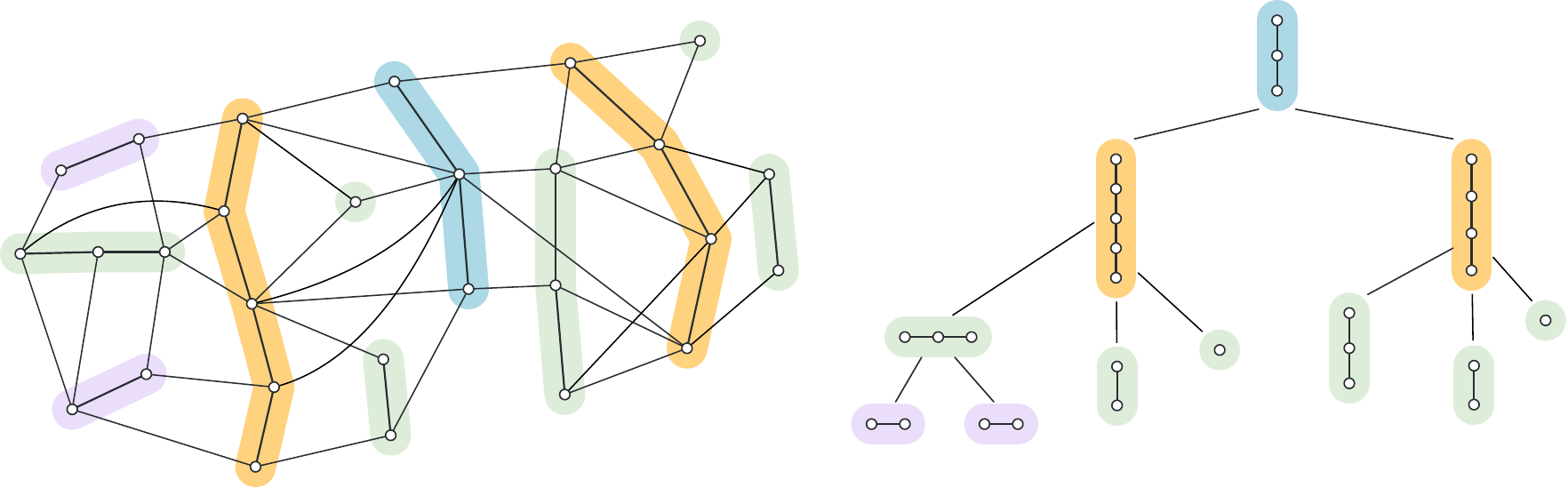}
    \caption{An example of a shortest path decomposition for a graph with unit edge lengths.
    The tree on the right encodes the recursive decomposition given by removal of a shortest path from each connected component.
    It certifies that $\mathrm{SPDdepth}$ of this graph is at most four.
    Observe that the left orange path becomes a shortest path only after removal of the blue path.
    }
    \label{fig:decomp}
\end{figure}

It turns out that the relaxed construction works in every proper minor-closed graph class.
Indeed, Abraham and Gavoille~\cite{Abraham06} proved that there is a function $g \colon \nn \to \nn$ 
such that every graph $G$ excluding the clique $K_h$ as a minor is $g(h)$-path separable\footnote{The definitions in~\cite{Abraham06, diot2010path} are slightly different: they involve sequences of path families and use balance parameter $1/2$ but they can be easily adjusted to work in the form discussed here.}.
By removing the paths in the balanced separator and performing this construction recursively on each remaining connected component, we obtain a so-called \coldef{shortest path decomposition} (SPD)~\cite{AbrahamFGN22}; see \Cref{fig:decomp} and \Cref{def:spd}.
It can be regarded as a realization of the graph measure \coldef{SPDdepth} defined as follows: $\mathrm{SPDdepth}(G) = 1$ when $G$ is a path and $\mathrm{SPDdepth}(G) \le k$ when $G$ contains a shortest path $P$ such that 
$\mathrm{SPDdepth}(C) \le k-1$ for each connected component $C$ of $G - V(P)$.
It follows that when $G$ is $K_h$-minor free then $\mathrm{SPDdepth}(G) \le g(h)\cdot \log |V(G)|$.
This construction enables one to lift many results from planar graphs to every proper minor-closed class; see the last column in \Cref{tab:applications}.

The Abraham-Gavoille proof is constructive and 
provides an algorithm to find the balanced separator in time $f(h)\cdot\poly(|V(G)|)$ for some function $f \colon \nn \to \nn$.
It relies on the Graph Minor Structure Theorem (GMST) and 
using its recent great refinement~\cite{gorsky2025polynomialboundsgraphminor}
one can also construct the separator in randomized fully-polynomial time.
The function $g$ above can be improved to polynomial as well.
What is more problematic is the dependence on the graph size.
While in planar and bounded-genus graphs the shortest path separators can be computed in linear time~\cite{thorup2004compact, kawarabayashi2011linear}, the algorithm from~\cite{Abraham06} requires at least quadratic time (see \Cref{sec:overview:abraham} for more details).
This undermines the applicability of shortest path separators 
compared to other separator theorems in minor-free graphs, concerning square-root separators~\cite{wulff2011separator, BonnetKLLM26}, $r$-divisions~\cite{Frederickson87, Chang25}, and padded decomposition~\cite{klein1993excluded}.
In particular, Chang and Conroy~\cite{Chang25} asked
whether the running time of~\cite{Abraham06} can be improved below quadratic.

\subsection{Our results}

We show that an SPD of a $K_h$-minor-free graph can be computed in near-linear time if we settle for a decomposition of polylogarithmic depth.
This is only a mild disadvantage in many applications where polylogarithmic factors appear nevertheless.
At the same time we keep the dependence on $h$ in check,
while many algorithms in graph minor theory suffer from ``galactic'' dependencies on $h$ (see \Cref{sec:overview:abraham}).
Below, by a weighted graph we mean a graph with positive weights on edges in which the length of a path refers to the sum of weights of its edges.

\begin{restatable}{theorem}{thmSpd}
\label{thm:intro:spd}
    Given a $K_h$-minor-free $n$-vertex connected weighted graph $G$, one can
      compute a shortest path decomposition of $G$ with depth \[\poly(h)\cdot \log^7 n\] in time
      \[ 2^{\poly(h)} \cdot n\log^{23} n.\]
\end{restatable}

The polynomial factors $\poly(h)$ depend on the polynomial in the GMST by Gorsky, Seweryn, and Wiederrecht~\cite{gorsky2025polynomialboundsgraphminor}.
Its degree is currently estimated as 2300 and so the polynomial bounds in \Cref{thm:intro:spd} are high but  they can be pinned down.

\Cref{thm:intro:spd} is a corollary of a more general statement (\Cref{thm:template-decomp}).
Consider a game in which an adversary gives us some spanning tree $T$ of a $K_h$-minor-free graph $G$.
We select $\poly(h)\cdot \log^6 n$ ancestor-descendant paths from $T$ and remove their vertices from $G$.
Then the game recurses into each remaining connected component, where again an adversarial spanning tree is chosen and we must build another separator. 
We prove that we can always finish this game in $\poly(h)\cdot \log n$ rounds by employing a path-selecting algorithm with the same total running time as in \Cref{thm:intro:spd}.
We believe that the Abraham-Gavoille proof works in this generalized setting as well (see also discussion in~\cite{Bhattacharyya12}) but we are not aware of any published proof of such a statement.

Our algorithm does not need to compute any form of the structural decomposition and does not work with any surface embeddings. 
Its correctness proof however leverages the existence of the structural decomposition to justify that certain subgraphs do not contain a large apex grid as a minor.

The most innovative part of the proof is an application of a protocol for the \coldef{secret-guessing game} by Razborov~\cite{razborov2005guessing} which is in turn based on  Reed-Solomon codes.
The secret-guessing game is played against an oracle which knows a set of $k$ secrets in a large universe $U$ and, when asked for a subset $S \sub U$, it returns 0 or 1 with the following guarantees.
When $S$ contains all the secrets then the answer must be 1, when $S$ contains no secrets then the answer must be 0, and otherwise the answer can be arbitrary. 
The protocol asks $2^{\Oh(k)}\log|U|$ queries to the oracle and, based on the answers, efficiently computes a small set that is guaranteed to contain at least one secret.
In our setting, the secrets correspond to the apices from a bag of the structural decomposition and the oracle is implemented via an algorithm that approximates treewidth of a given subgraph (see \Cref{lem:radius:apex-detection}).
This surprising connection has been discovered when working with an LLM (see \Cref{sec:ai} for more details).
A deeper technical overview is postponed to \Cref{sec:overview}.

\subsection{Applications}
\label{sec:intro:app}

The efficient algorithm for computing SPD (and its more general variant) unlocks the possibility to design near-linear-time algorithms for $K_h$-minor-free graphs and digraphs, in areas where efficient algorithms have been so far limited to (di)graphs on surfaces.
In this work we cover the most direct consequences of our decomposition theorems;
more potential applications are discussed in \Cref{sec:conclusion}.
The applications considered in this article are the following.

\begin{enumerate}
    \item A $(1+\eps)$-approximate distance oracle with near-linear preprocessing time and polylogarithmic query time.
    \item A directed reachability oracle with near-linear preprocessing time and polylogarithmic query time.
    \item Near-linear-size directed reachability emulators constructible in near-linear time.
    \item A dynamic data structure for maintaining directed reachability with worst-case query and update time $\Ot_h(n^{2/3})$. 
\end{enumerate}

The first two results constitute the first constructions with preprocessing time $n^{1+o(1)}$ and query time $n^{o(1)}$.
The third result forms a stepping stone towards the last one, which improves upon query/update time $\Oh_h(n^{1-\Omega(1/h^2)})$.
To keep the focus of this introduction, below we discuss only the first result in detail.
The remaining ones are treated in \Cref{sec:app}, where we also 
provide the necessary background and discuss earlier works.

\paragraph{Approximate distance oracle.}

For a graph $G$ and stretch parameter $\alpha \ge 1$, an \coldef{$\alpha$-approximate distance oracle} is a data structure that, given $u,v \in V(G)$, 
outputs a number $\delta$ satisfying  $d_G(u,v) \le \delta \le \alpha \cdot d_G(u,v)$.
See, e.g.,~\cite{thorup2005approximate, wulff2013approximate, abboud2023stronger} for more background on distance oracles in general graphs.

There are three efficiency measures in the design of static data structures: the {preprocessing time} required to initialize the data structure, the amount of space occupied, and the time needed to address a single query.
Optimizing space used to be prioritized over the preprocessing time but the recent surge of interest in almost-linear-time computation has sparked more systematic research on efficiently constructible data structures~\cite{AbboudKLPGSYY25, Korhonen25, mozes2026distancesplanargraphsfree, Li26}.

Thorup~\cite{thorup2004compact} exploited shortest path separators to construct two versions of $(1+\eps)$-approximate distance oracles for planar graphs.
The first one has preprocessing time $\Oh(n \log^2(n) /\eps)$ and query time $\Oh(\log (n) / \eps)$.
The second one has preprocessing time $\Oh(n \log^3(n) /\eps^2)$ and query time $\Oh(1 / \eps)$.
Both utilize $\Oh(n \log(n) /\eps)$ space.
See \cite{kawarabayashi2011linear, Wulff16, chan2019faster, Hung21, Le23} for later improvements.
An exact distance oracle (i.e., for $\alpha = 1$) with query time $\log^{2+o(1)} (n)$ and preprocessing time $n^{1+o(1)}$ has been recently proposed in~\cite{mozes2026distancesplanargraphsfree}. 

The main idea in~\cite{thorup2004compact} is that when $P$ is a shortest path in $G$ and $v \in V(G)$ is any vertex then one can construct a set $A$ of $\Oh(1/\eps)$ ``portals'' on $P$ so that any path from $v$ to any vertex on $P$ can be stretched by a factor $(1+\eps)$ to visit a point from $A$.
Consequently, when $P$ is being removed as a separator path then for each vertex $v$ we only need to remember its connections to the portals.
When working with a shortest path decomposition of depth $\Oh(\log n)$, this gives $\Oh(\log (n)/\eps)$ portals per vertex in total.

In minor-free graphs, one can construct linear-space oracles with polylogarithmic query time via the Abraham-Gavoille theorem~\cite{kawarabayashi2011linear} and with constant query time via tree covers~\cite{chang2024shortcut}.
Both constructions suffer from high preprocessing time.
An oracle with near-linear preprocessing time has been given for apex-minor-free graphs using the local treewidth property but only under the assumption that the maximum distance ratio (i.e., the metric stretch) is polynomial~\cite{Wlodarczyk25}.
Apart from these, there exist exact distance oracles 
for unweighted minor-free graphs with subquadratic space and preprocessing time, based on VC set systems~\cite{LeW24, Karczmarz25}.

As a corollary from \Cref{thm:intro:spd}, we construct the first $(1+\eps)$-approximate distance oracle for $K_h$-minor-free graphs with near-linear preprocessing time and polylogarithmic query time.
Specifically, in \Cref{thm:oracle:main} we obtain:
\begin{itemize}
    \item preprocessing time: \( n \cdot \br{ 2^{\poly(h)} \cdot \log^{23} n + \poly(h)\cdot \eps^{-1} \cdot \log^9 n}\),
    \item query time: $\poly(h)\cdot \eps^{-1} \cdot \log^7 n$,
    \item space: $\poly(h)\cdot \eps^{-1} \cdot n\log^7 n$.
\end{itemize}

There exist efficient $(1+\eps)$-approximate distance oracles for directed planar graphs as well, also based on shortest path separators~\cite{thorup2004compact, Hung21}.
We find it plausible that these too can be generalized to minor-free digraphs but their construction becomes more complicated.
We leave this direction for future work and in directed graphs we only study data structures for reachability
(see \Cref{sec:app:reach-oracle}).

\subsection{Organization of the paper}
We provide
 an extensive technical overview in \Cref{sec:overview}, 
which is intended to guide the reader through the technical sections.
In \Cref{sec:prelim} we introduce all the necessary definitions and conventions, and gather the external results on which we rely.
The proof of the main theorem spans Sections \ref{sec:radius} and~\ref{sec:general}.
To help the reader follow the proofs, each function and constant therein appears with a subscript reference to the statement where it has been introduced.
In \Cref{sec:app} we discuss the remaining applications in detail and provide the corresponding proofs.
We conclude and suggest further research questions in \Cref{sec:conclusion}.
We also provide Appendix \ref{sec:appendix} containing proofs omitted from preceding sections, as well as 
 the AI disclosure.

\section{Technical overview}
\label{sec:overview}

In this section we outline the main ideas employed in the proof of \Cref{thm:intro:spd} and its more general variant (\Cref{thm:template-decomp}).
We also compare our techniques to previous works and identify the main challenges that had to be overcome.

\subsection{The Abraham-Gavoille algorithm}
\label{sec:overview:abraham}
First, let us briefly review the algorithm by Abraham and Gavoille (see \cite{Abraham06-full} for its full version).
It runs in two phases, each with current running time bound being at least quadratic in the graph size.
As explained shortly, further improvements in algorithmic GMST could make the first phase run in almost-linear time, however probably at the expense of a~non-elementary dependence on the excluded minor size.

The first phase is to compute a {\em structural decomposition} of the given $K_h$-free graph $G$.
We briefly explain this concept. 
A graph is called \coldef{$s$-near-embeddable}~\cite{DujmovicMR17, gorsky2025polynomialboundsgraphminor} if it can be obtained from a graph embeddable on a surface of Euler genus $\le s$ via two operations.
The first one is replacement of $\le s$ selected faces with \coldef{vortices} which are, simply speaking, graphs of pathwidth $\le s$ with the corresponding path decomposition ``governed'' by the facial ordering of embedded vertices.
The second operation inserts $\le s$ vertices, called the \coldef{apices}, which can be adjacent to any other vertex.
Next, let \coldef{$\torso(G,X)$} denote the graph obtained from $G$ by replacing each connected component $C$ of $G-X$ with a clique on $N_G(C)$.
A \coldef{structural decomposition} of $G$ is a tree decomposition such that for its every bag $X$, the graph $\torso(G,X)$ is $s$-near-embeddable.
It is sometimes also called a {\em clique-sum decomposition}. 
The original GMST~\cite{robertson2003graph} states that there exists a function $\mathrm{gmst} \colon \nn \to \nn$ so that every $K_h$-minor-free graph admits such a decomposition with $s= \mathrm{gmst}(h)$.
The polynomial GMST~\cite{gorsky2025polynomialboundsgraphminor} provides bound $\mathrm{gmst}(h) \in \Oh(h^{2300})$.

Denoting $n = |V(G)|$, a structural decomposition can be constructed in time $f(h)\cdot n^2$~\cite{kawarabayashi2012disjoint} with a ``galactic'' dependence on $h$.
The recent advances in GMST yield algorithms with running time $2^{\poly(h)}\cdot n^4\log n$ \cite[Theorem 16.1]{gmst-full} and (randomized) $(h+n)^{\Oh(1)}$ \cite[Theorem 17.8]{gmst-full}.
Regarding subquadratic time, $K_h$-minor testing can be performed in time $f(h)\cdot n^{1+o(1)}$~\cite{KorhonenPS24} and, according to the discussion in ~\cite[Section ``Outlook'']{KorhonenPS24}, this approach could possibly help in computing the structural decomposition. 
We remark that the function $f$ in \cite{KorhonenPS24} is also galactic since this algorithm employs a dynamic variant of Courcelle's theorem to evaluate a complicated logical formula.  

In the second phase, the algorithm processes the centroid bag $X$ of the structural decomposition.
Then each connected component of $G-X$ has at most $\frac{|V(G)|}{2}$ vertices. 
The algorithm essentially looks for a shortest path separator in $\torso(G,X)$ however some additional gadgets are needed to encode the sizes and locations of the components of $G-X$.

Assuming that the input graph is near-embeddable, one can first remove all the apices, which form singleton shortest paths.
Then one seeks a small family of shortest paths whose removal decreases the Euler genus of the surface, while possibly increasing the number of vortices by one~\cite[Lemma 6]{Abraham06-full}.
When Euler genus drops to zero, then a small path family forming a balanced separator can be found by generalizing the argument from planar graphs~\cite[Lemma 10]{Abraham06-full}.
Both these procedures run in $\Oh(n)$ steps, each including a subroutine interacting with the entire embedding.

\subsection{Excluded apex minor}
\label{sec:overview:apex-free}

We begin our algorithm description from the simplest case where the given graph $G$ is apex-minor-free.
Let $\agrid{q}$ denote the $q\times q$-grid plus a universal vertex adjacent to any other vertex; we call it an \coldef{apex grid}.
Every apex graph is a minor of some apex grid so we can assume that $G$ is  $\agrid{q}$-free for some $q$.
We will take advantage of the \coldef{local treewidth property} with polynomial bounds~\cite{GorskySTW26} which states that
every $\agrid{q}$-free graph with diameter $d$ has treewidth bounded by $d \cdot L_q$ where $L_q = \poly(q)$.

Let $T$ be any spanning tree of $G$.
We refer to ancestor-descendant paths in $T$ as \coldef{$T$-paths}.
Our goal is to find a small family of $T$-paths whose vertex union forms a balanced separator in $G$.
In the context of a shortest path decomposition, the tree $T$ is chosen as a tree of shortest paths rooted at any vertex.
Then every $T$-path is a shortest path in $G$.

The first step is to compute the classic \coldef{heavy-light partition}~\cite{sleator81} for the tree $T$.
Consider an edge $uv \in E(T)$ where $u$ is a parent of $v$.
The edge $uv$ is marked as \coldef{heavy} if $v$ has the largest subtree among all the children of $u$, breaking ties arbitrarily.
All other edges are called \coldef{light}.
Observe that moving to a parent via a light edge increases the size of a subtree by at least factor two, hence every ancestor-descendant path in $T$ traverses at most $\log n$ light edges.

\begin{figure}[h]
    \centering
    \includegraphics[width=\textwidth]{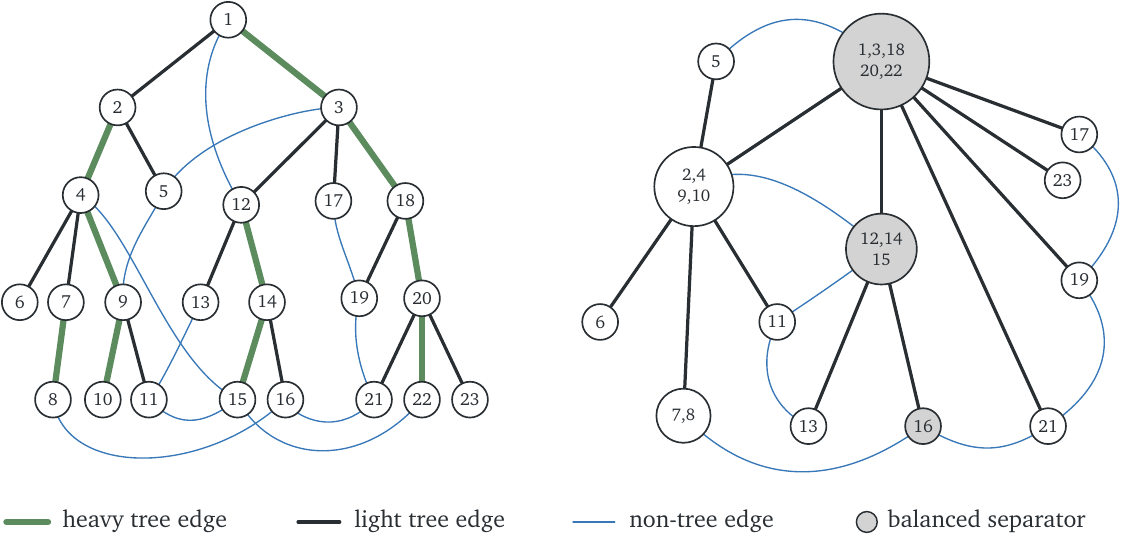}
    \caption{Left: a heavy-light partition of a spanning tree $T$ in graph $G$.
    The heavy tree edges are drawn as thick green, the light tree edges are black, and the non-tree edges in $G$ are thin blue.
    Right: the low-diameter graph $H$ obtained by contracting all the heavy edges.
    For legibility, the non-tree edges are drawn only between nodes that are not being connected via a tree edge.
    Each branch set corresponds to a vertex set of some $T$-path.
    The nodes marked gray form a separator in $H$; they correspond to three $T$-paths in $G$.
    }
    \label{fig:heavy-light}
\end{figure}

Let $H$ be a graph obtained from $G$ by contracting all the heavy edges (see  \Cref{fig:heavy-light}).
Note that $H$ is also  $\agrid{q}$-free.
We set the weight of $v \in V(H)$ as the number of vertices contracted to it.
Observe that every branch set corresponds to a $T$-path so it suffices to find a small-size balanced separator in $H$ with respect to the chosen weights.
Every vertex in $H$ is at distance at most $ \log n$ from the branch set of the root of $T$ so the local treewidth property implies that $\tw(H) \le  t := 2L_q\cdot \log n$.
Taking a centroid bag of the corresponding tree decomposition yields a balanced separator in $H$ of size $t+1$.
To build an SPD, we can remove the corresponding $T$-paths one by one and then repeat this argument in every remaining connected component.

The last issue is that the proof in~\cite{GorskySTW26} does not translate into an efficient algorithm, hence
we still need to compute a tree decomposition of small width relying on the assumption $\tw(H) \le t$.
Note that we cannot use any of the standard treewidth approximation algorithms with exponential dependence on $t$ since in our case $t = \Omega(\log n)$.
We also cannot run the polynomial-time $\Oh(\sqrt{\log t})$-approximation algorithm by \cite{FeigeHajiaghayiLee08} because it requires solving a semi-definite program while we aim at near-linear time.
To mitigate this, we use the algorithm by Fomin, Lokshtanov, Saurabh, Pilipczuk, and Wrochna~\cite{FominLSPW18} that, given an $n$-vertex graph $H$  and integer $t$, runs in time $\poly(t)\cdot n\log n$ and either computes a tree decomposition of $H$ of width $\Oh(t^2)$ or reports that $\tw(H) > t$.
As a result, we obtain a tree decomposition of $H$ of width $ \poly(q)\cdot \log^2 n$ and from it we extract a balanced separator in $G$ consisting of $ \poly(q)\cdot \log^2 n$ many $T$-paths. 

\subsection{Small number of apices}
\label{sec:overview:apices}

The central part of the analysis is to understand what happens when we introduce a small set of \coldef{apices}.
Consider now a graph $G$ which contains a set $A_G$ of size $k$ so that $G-A_G$ is $\agrid{q}$-free.
This corresponds to the case when $G$ has only one bag in the structural decomposition (see \Cref{lem:prelim:almost-embed-apex-free}).
The values of $q,k$ will be bounded by a polynomial in the size of the excluded clique minor, due to the polynomial GMST. 

\paragraph{Known techniques.}
The specification of the sought separator allows us to first remove $A_G$ as $k$ singleton paths and then execute the simple procedure for the apex-grid-free graph $G-A_G$.
The main challenge though is that we do not know the set $A_G$  and we must operate only under the assumption that it exists.
Indeed, the current-best algorithm to find a $k$-sized vertex set that hits every minor model of an apex graph $J$ requires time $f(|J|,\,k)\cdot n^2$ 
where the function $f$ grows very fast as $|J|$ increases~\cite{SauST22}.
So far, this has been improved to linear-time only for the special case of vertex deletion to a planar graph~\cite{JansenLS14}.
An alternative could be to find a minor model of an even larger apex grid (if it exists)  and then extract one apex out from it using the techniques from~\cite{KorhonenPS24}.
This would however increase the size of the excluded apex grid in an exponential fashion, likewise increasing the separator size, and lead to even higher parametric dependence in the running time. 

Another potential way to detect $A_G$ would be to exploit the assumption that we will work with a quotient graph of small diameter $d \approx \log n$.
Inspecting the proofs in~\cite{GorskySTW26} suggests that 
one of the apices could be detected if we are given a minor model of a sufficiently large grid $g \times g$. 
Such a grid minor must exist in a graph of sufficiently high treewidth.
In our case  $g = \Omega(\log n)$ so we would need an algorithm that constructs a minor model of the $g\times g$-grid in time $\poly(g)\cdot n\log^\Oc n$.
Unfortunately, the known algorithms for this task require 
either exponential dependence on $g$~\cite{KorhonenPS24} or high-polynomial dependence on $n$~\cite{ChekuriC16}.

\paragraph{Our construction.}
We apply the heavy-light partition in the same way as before, obtaining a quotient graph $H$ of logarithmic diameter $d$.
Let $A \sub V(H)$ denote the vertices whose branch sets contain at least one vertex from $A_G$.
Then $|A| \le k$ and $H-A$ is $\agrid{q}$-free, as a minor of $G-A_G$.
Our current goal is to compute a vertex set $Y \sub V(H)$ of size $\poly(q,d)$ that either forms a balanced separator in $H$ or it intersects $A$. 
In the second scenario, the branch sets of $Y$ correspond to a small family of $T$-paths which intersects $A_G$.
Removing these paths decreases the number $k$ of apices in the graph $G$.
Consequently, the second scenario can occur at most $k$ times and afterwards we are guaranteed to arrive at the apex-grid-free case where the algorithm must output a small balanced separator in $H$.
Below we formulate our current goal formally.
We assume $k\le q$ to simplify the formulas.

\begin{restatable}[Tree decomposition or apex detection]{proposition}{propRadius}
\label{lem:radius:apex-detection} 
    There exists a polynomial function $f_{\ref{lem:radius:apex-detection}} \colon \nn \to \nn$ and an~algorithm with the following specification.
    \begin{itemize}
        \item {\bf Input:} $n$-sized connected graph $H$; positive integers $d, q$,
        \item {\bf Assumptions:} $\diam(H) \le d$; $H$ admits an (unknown) $\agrid{q}$-deletion set $A$ of size $k \le q$,
        \item {\bf Running time:}
        \[2^{O(q^2)}\cdot n \br{ d^{21}\log n + d^8 \log^3 n}\]
        \item {\bf Output:}
        \begin{enumerate}
            \item either a tree decomposition of $H$ of width $\le d^6 \cdot f_{\ref{lem:radius:apex-detection}}(q)$, or
            \item a vertex set $Y \sub V(H)$ of size $\le  dq^2 + 1$ that is guaranteed to intersect $A$.
        \end{enumerate}
    \end{itemize}
\end{restatable}

Observe that the first outcome immediately gives us a balanced separator.
In order to simplify this sketch, assume for a moment that we have access to an oracle that computes treewidth of a graph exactly.
Let $\beta = d\cdot (2d\cdot L_q) \cdot \fref{lem:radius:gluing}(q) + q$
where $\fref{lem:radius:gluing}$ is a polynomial function to be specified later.
It is essential that $\beta = \poly(q,d)$. 

First, we test if $\tw(H) \le \beta$.
If this is the case, we can construct a tree decomposition of approximate width, leading to the first outcome.
In the remainder let us assume that $\tw(H) > \beta$.
Let $R$ be any spanning tree of $H$ with depth $\le d$ 
with root $r$.
If $r \in A$ then returning any set $Y$ containing $r$ works for our purposes and so this is the easy case. 
Let us further assume that the root $r$ is not an apex from $A$.

Consider the trees $R_1,\dots,R_\ell$ of the forest $R - r$.
At most $k$ of them may intersect $A$.
Let us refer to the indices of these trees as \coldef{red}.
We would like to choose a set of $k$ indices $i_1,\dots,i_k$ from $[\ell]$ so that at least one of them is red.
Then we will mark the roots of the subtrees $R_{i_j}$ for $j \in [k]$ and iterate this process. %
For now we focus only on the first iteration and we will analyze progress in the next subsection. 

We move on to the procedure selecting the indices $i_1,\dots,i_k$.
We will prepare a family of \coldef{query sets} $S \sub [\ell]$ and for each of them we will test treewidth of the subgraph of $H$ induced by $V_S := \bigcup_{i \in S} V(R_i)$.
Let us make two observations on how the red indices affect $\tw(H[V_S])$.

\begin{figure}[h]
    \centering
    \includegraphics[width=0.7\textwidth]{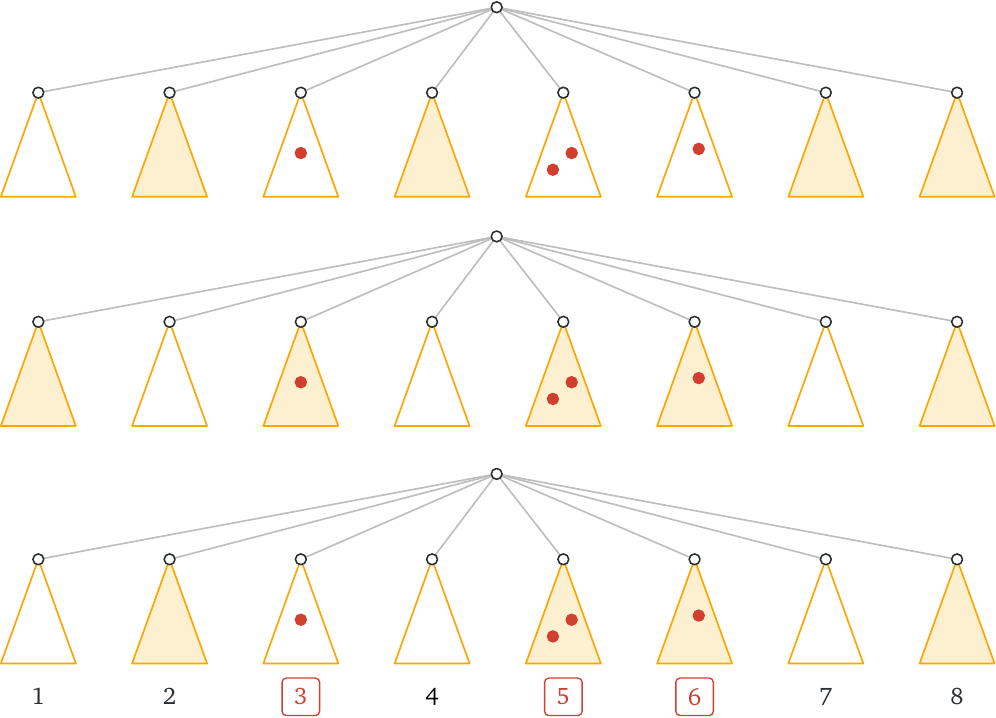}
    \caption{A schematic view on the tree $R$ and the subtrees hanging from the root.
    The vertices from $A$ are marked as red.
    The subtrees with numbers 3,5,6 intersect $A$ so these are the red indices.
    In each scenario we consider a subset $S \sub [8]$, corresponding to subtrees highlighted in orange, and we test treewidth of the subgraph of $H$ induced by the orange subtrees, that is, $H[V_S]$.
    In the top scenario, $S$ does not contain any red indices so $\tw(H[V_S]) \le 2d\cdot L_q$.
    In the middle scenario, $S$ contains all the red indices so $\tw(H[V_S]) > 2d\cdot L_q$.
    In the bottom scenario, neither of these cases holds and we cannot say anything about $\tw(H[V_S])$.
    }
    \label{fig:separate}
\end{figure}

\begin{enumerate}
    \item Suppose that $S$ contains no red indices.
We claim that this implies $\tw(H[V_S]) \le 2d\cdot L_q$.
By the assumption that $r \not \in A$ we infer that the entire set $V_S \cup \{r\}$ is free of apices.
The graph $H[V_S \cup \{r\}]$ is thus $\agrid{q}$-free and, moreover, it has radius $\le d$. 
It follows that its treewidth is at most $2d\cdot L_q$ which also upper bounds $\tw(H[V_S])$.

\item Suppose now that $S$ contains all the red indices.
We claim that in this case $\tw(H[V_S]) > 2d\cdot L_q$.
Suppose otherwise and let $B = V(H) \sm V_S$.
The radius of $H[B]$ is at most $d$, $B \cap A = \emptyset$, and $\tw(H-B) \le 2d\cdot L_q$ which implies that $\tw(H - (A \cup B)) \le 2d\cdot L_q$.
We prove in \Cref{lem:radius:gluing} that when the  $\agrid{q}$-free graph $H-A$ has a treewidth-$w$ modulator of induced radius $r$ then $H-A$ cannot contain a large grid minor.
Specifically, 
we show that $\tw(H-A) \le r w \cdot \fref{lem:radius:gluing}(q)$ for some polynomial function $\fref{lem:radius:gluing}$.
This implies that \[\tw(H) \le \tw(H-A) + |A| \le d(2d\cdot L_q) \cdot \fref{lem:radius:gluing}(q) + q = \beta.\]
But this contradicts our initial assumption that $\tw(H) > \beta$; otherwise we would terminate the algorithm at the very beginning.
Consequently, in this case $\tw(H[V_S])$ must be larger than $2d\cdot L_q$.
\end{enumerate}

These two observations enable us to distinguish query sets $S \sub [\ell]$ with no red indices from the ones containing all the red indices, by evaluating treewidth of the graph $H[V_S]$. 
It turns out that this is already sufficient to ``guess'' at least one red index by testing only $2^{\Oh(k)}\log \ell$ query sets.
To this end, we implement a protocol for the so-called {\em secret-guessing game}.

\subsection{Secret-guessing game}
\label{sec:overview:secret}

The described task can be abstracted as the following game played against an oracle.
The oracle knows a set $I$ of $k$ ``secrets'' from $[\ell]$ and, when asked for a subset $S \sub [\ell]$, it returns 0 or 1 with the following guarantees:
\begin{itemize}
    \item when $S$ contains no secrets, then the answer must be 0,
    \item when $S$ contains all the secrets, then the answer must be 1,   
    \item otherwise the answer may be arbitrary. 
\end{itemize}

This kind of game was first studied in \cite{Chung_Graham_Leighton_2001, Noga07} and it constitutes a special case of {\em threshold group testing}~\cite{damaschke2006threshold, Chen09}.

Our goal is to ask a small number of queries $S \sub [\ell]$ and, based on the oracle's answers, return a small set $J$ that intersects $I$.
This is the best we can hope for, as already for $k=2$ it is impossible to discover the entire secret set~\cite{Noga07}.
For example, consider $k=2$ and $\ell=3$.
The oracle  answers 1 when given any subset $S$ of size $\ge 2$, it answers 0 when $|S| \le 1$, and every size-2 subset of $[\ell]$ is consistent with the oracle's answers.

From the information-theoretical point of view,
it is easy to design a good strategy that outputs a size-$k$ set containing at least one secret.
Using \coldef{$(\ell,2k)$-universal sets}~\cite{naor1995splitters} one can construct a family $S_1,S_2,\dots,S_s \sub [\ell]$ of size $s = 2^{\Oh(k)}\log \ell$ with the following guarantee: for every pair of disjoint size-$k$ sets $I_1,I_2 \sub [\ell]$ there exists $i \in [s]$ for which $I_1 \sub S_i$ and $I_2 \cap S_i = \emptyset$.
It follows that when $I_1,I_2$ are disjoint then at most one of  them can be consistent with the oracle's answers: the
 $i$-th query makes the oracle give different answers depending on whether $I = I_1$ or $I = I_2$.
In other words, every two consistent sets must intersect.
Any strategy with this property is called \coldef{$k$-separating}.
Consequently, after asking all the $s$ queries and collecting the answers, it is sufficient to output any size-$k$ set $J$ that is consistent with all the answers.
The same argument applies when the set $I$ has size not equal to $k$ but at most $k$.

The caveat is that 
there is no easy way to implement the last step algorithmically.
Given a vector of the oracle's answers, finding a size-$k$  set that is consistent with the answers boils down to solving an instance of the {\sc Hitting Set} problem, which is W[2]-hard when parameterized by the solution size.
Note that we cannot use any approximate solution to this {\sc Hitting Set} instance because the separating property works only for sets of size $k$ or smaller.

Alon, Guruswami, Kaufman, and Sudan~\cite{Noga07} as well as 
Razborov~\cite{razborov2005guessing} proposed protocols with efficient algorithms for {\em decoding}  the oracle's answers.
We will rely on Razborov's protocol
which asks $2^{\Oh(k)}\log \ell$ queries and decodes the  answers in time $2^{\Oh(k^2)}\log^2 \ell$ (see \Cref{thm:secret}).
We use this result as a black box 
but we provide a brief overview of the machinery behind it in \Cref{sec:appen:secret:overview}.
On a high level, the protocol utilizes error-correcting codes
 to reduce the universe size to $\Oh_k(\log\log \ell)$ where solving {\sc Hitting Set} with an XP algorithm takes negligible~time.

\paragraph{Small number of apices: continued.}
With the secret-guessing protocol at hand, we can finish the proof sketch of \Cref{lem:radius:apex-detection}.
Start with $Y_0 = \{r\}$ where $r$ is the root of tree $R$, consider the trees $R_1,\dots,R_\ell$ of $R - Y_0$ and execute the protocol to find a subset $J \sub [\ell]$ of size $k$ containing at least one red index.
This is done with $2^{\Oh(k)}\log \ell$ calls to the treewidth-computing oracle.
Set $Y_1$ to be $Y_0$ plus the roots of the subtrees $R_{j}$ for $j \in J$ and repeat this procedure.
To analyze the progress, we consider a measure $\Phi_i$ being the sum of distances from $a \in A$ to $Y_i$ along the tree $R$.
Initially, we have $\Phi_0 \le |A|d \le kd$.
As long as $Y_i \cap A = \emptyset$, we are guaranteed that $Y_{i+1}$ contains a root of a subtree accommodating some $a \in A$ hence $\Phi_{i+1} < \Phi_i$.
Consequently, after $kd$ iterations we must hit some vertex from $A$.

\begin{figure}[h]
    \centering
    \includegraphics[width=0.7\textwidth]{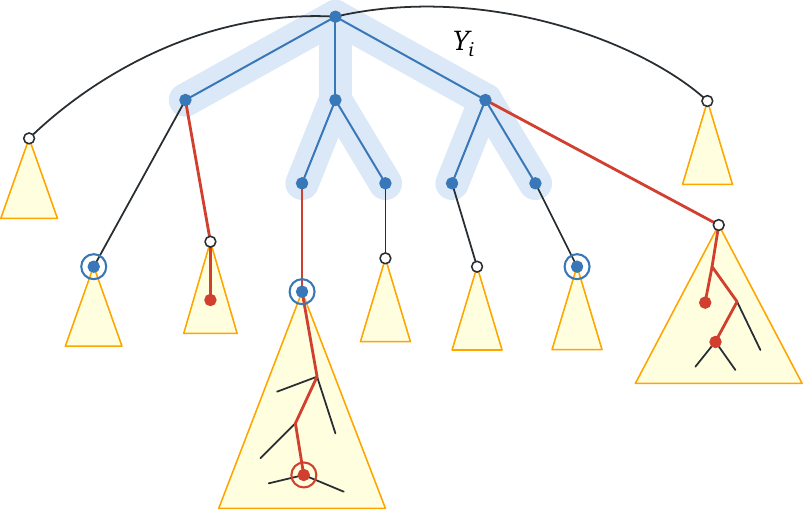}
    \caption{The argument showing that  $\Phi_{i+1} < \Phi_i$.
    The vertex set highlighted in blue is the set $Y_i$.
    The vertices in blue circles are being included in $Y_{i+1}$.
    The vertices from $A$ are marked red, together with the paths connecting them to $Y_i$.
    In the iteration $i+1$ one of these paths will be shorter; here this is the case for the vertex in a red circle.
    }
    \label{fig:progress}
\end{figure}

The last issue is the implementation of the treewidth-computing oracle.
It should run in near-linear time in the graph size and with polynomial dependence on the treewidth bound $t = 2d \cdot L_q$ (recall that $d = \log n$).
There is no exact algorithm with such a specification but again we can rely on the quadratic-approximation algorithm from~\cite{FominLSPW18}.
To make it work as an oracle, we need a stronger separation for the value of $\tw(H[V_S])$ in the scenarios when $S$ contains no red indices or when it contains all the red indices.
Specifically, instead of $\le t$ versus $> t$ we need a separation of the form $\le t$ versus $> \Theta(t^2)$.
This can be achieved by adjusting the presented proof sketch with a higher initial threshold $\beta$ for $\tw(H)$.

\subsection{General case} 
\label{sec:overview:general}

Now we explain how the algorithm works in full generality.
Suppose that $G$ excludes $K_h$ as a minor.
The polynomial GMST~\cite{gorsky2025polynomialboundsgraphminor} states that $G$ admits a clique-sum decomposition into $s$-near-embeddable graphs, where $s = \poly(h)$.
Let $X$ denote the centroid bag of this decomposition; this means that $X$ forms a (possibly large) $\frac 1 2$-balanced separator.
Then $\torso(G,X)$ is $s$-near-embeddable and for every connected component $C$ of $G-X$ we have 
 $|N_G(C)| \le s$.
We refer to the latter property as being \coldef{$s$-adhesive}.
Observe that in the interesting case all the components of $G-X$ must be very small because otherwise some adhesion would form a small balanced separator.
Such a separator can be found efficiently using the algorithm by Feige and Mahdian~\cite{feige2006finding}.

Denote by $A_X \sub X$ the set of $\le s$ apices in the $s$-near-embedding of $\torso(G,X)$.
The only fact about an $s$-near-embedding that we will exploit is that after removal of the apices one obtains a graph without a large apex grid as a minor.
Precisely, the graph $\torso(G,X) - A_X$ is $\agrid{p}$-free, where $p = \Oh(s^3)$ (see \Cref{lem:prelim:almost-embed-apex-free}). 
In the remainder we upper bound $s$ by $p$ for the sake of simplicity.

\begin{figure}[t]
    \centering
    \includegraphics[width=0.9\textwidth]{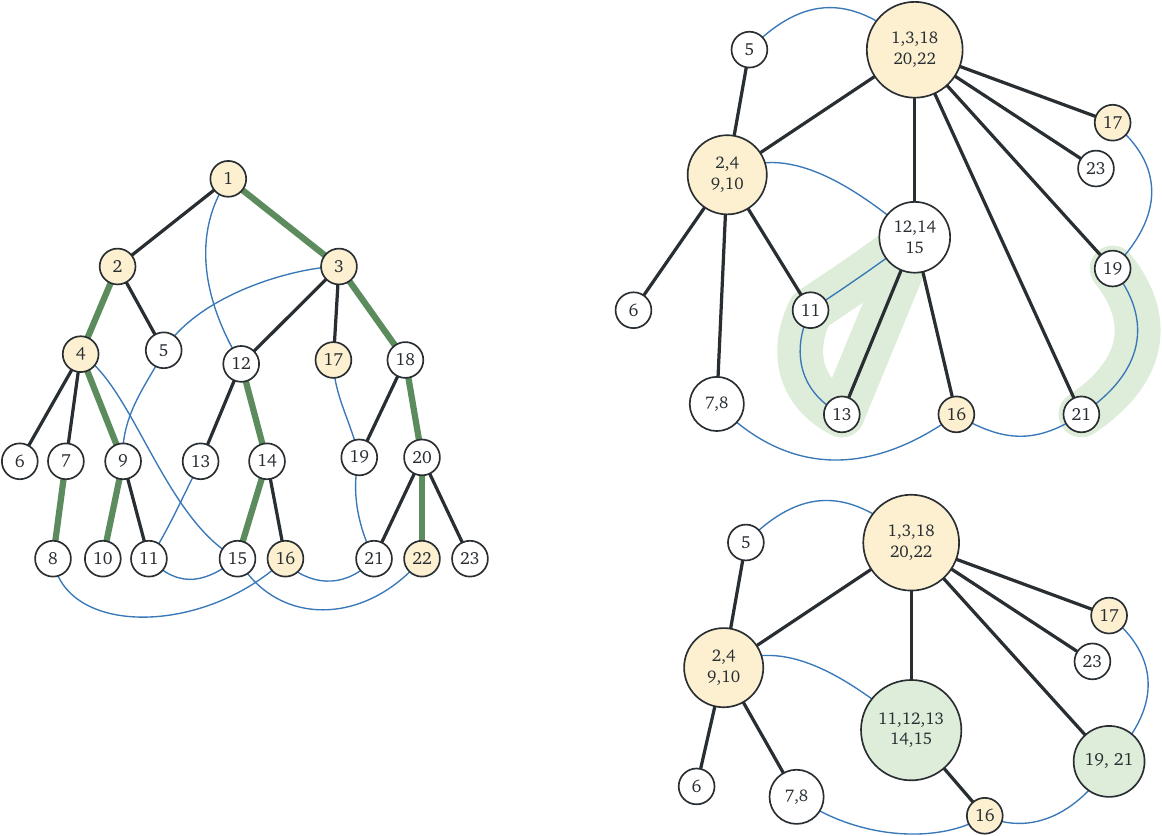}
    \caption{Adaptation of the example from \Cref{fig:heavy-light} to the two-step construction of $H$.
    The vertices in $X$ are marked orange on the left.
    On the top right, the heavy tree edges have been contracted and the orange vertices are those whose branch sets intersect $X$.
    In the second step, the highlighted edges between non-orange vertices  become contracted.
    Note that in the end the non-orange vertices form an independent set in $H$.
    In the final construction, the role of the set $X$ is replaced by the set $Z$ from an unbreakable decomposition.
    }
    \label{fig:truncate}
\end{figure}

Let us make another temporary assumption, namely that the set $X$ is known.
We do not assume knowledge of $A_X$.
Next, let $T$ be any fixed spanning tree of $G$.
We again consider the heavy-light partition of $T$ but this time we add one more contraction step, aimed at ``collapsing'' the topological structure of the other bags.
Now the graph $H$ is obtained from $G$ by (1) contracting the heavy edges of $E(T)$, and then (2) contracting all edges between any two heavy $T$-paths that are disjoint from $X$; see \Cref{fig:truncate}.
As contractions cannot increase diameter, we still have $\diam(H) \le 2\log n$.
Let $A \sub V(H)$ denote the vertices whose branch sets  intersect $A_X$; it holds that $|A| \le |A_X| \le p$.

The reason behind the second step is to ensure that the connected components of $G-X$ only ``affect'' an independent set in $H$.
As a result, a minor model of a large apex grid in $H$ can be turned into a minor model of a large apex grid in $\torso(G,X)$. 
The same relation holds for $H-A$ and $\torso(G,X) - A_X$.
We use this observation to argue that $H-A$ excludes $\agrid{q}$ as a minor, where $q$ is slightly larger than~$p$.
Consequently, we arrive at the setting considered in \Cref{lem:radius:apex-detection}.
It supplies us with a vertex set $Y \sub V(H)$ of size $\poly(q,\log n) \in \poly(h,\log n)$ which is either a balanced separator in $H$ or intersects $A$.
In the first case the branch sets of $Y$ form a balanced separator in $G$.
In the second scenario, the branch sets of $Y$ in $G$ contain at least one vertex from $A_X$,
so removal of them makes progress towards making $\torso(G,X)$ apex-less.
Hence after $p$ iterations all the apices must be gone and then we are guaranteed to receive a balanced separator.

There is one more technical detail: because of the second contraction step, the branch sets in the minor model of $H$ do not necessarily correspond to $T$-paths in $G$.
Consider the first scenario in which the branch sets of $Y$ form a balanced separator in $G$.
The set $Y$ may contain a vertex $y$ whose branch set $B_y \sub V(G)$ is a union of multiple $T$-paths disjoint from $X$ (a green node on \Cref{fig:truncate}).
But then there exists a connected component $C$ of $G-X$ such that  $B_y \sub V(C)$.
Since $X$ is a centroid bag, the size of $C$ is at most $\frac{|V(G)|}{2}$.
Also, $X$ is $p$-adhesive, so $|N_G(C)| \le p$.
Hence we can replace $B_y$ with $N_G(C)$ and still obtain a balanced separator, larger by factor $p$,
which now is given by a family of $\poly(h,\log n)$ many $T$-paths.
The same issue occurs in the second scenario ($Y$ intersects $A$ and we want to decrease the number of apices) and it can be patched in the same way. 

Another minor issue is that after removal of some vertices, a different bag
of the structural decomposition may become the only centroid, which invalidates the argument that we will keep removing 
the apices from $\torso(G,X)$.
However, if this happens then one of the adhesions in the structural decomposition becomes a balanced separator, which leads to a win-win argument.

\paragraph{Unbreakability.} 
Finally, we get rid of the last unrealistic assumption:
we do not know how to quickly compute any form of the structural decomposition so we cannot assume that the set $X$ is known.
However, we can compute a good replacement for it via an \emph{unbreakable decomposition}.

A vertex set $Z \sub V(G)$ is called \coldef{$(r,k)$-unbreakable} if there is no vertex cut $(L,R)$ of order $|L \cap R|$ at most $k$ such that $|L \cap Z| > r$ and $|R \cap Z| > r$. 
We compute a tree decomposition of $G$ in which every bag is $(p,p)$-unbreakable and $p$-adhesive.
Such a decomposition always exists and it can be constructed 
in time $p^{\Oh(p^2)}\cdot n$ using the algorithm
by Korhonen~\cite{Korhonen25} which provides a decomposition with even stronger properties (called a {\em lean decomposition}).

Our replacement for $X$ will be the centroid bag $Z$ of the unbreakable decomposition.
Both sets $X,Z$ form $p$-adhesive balanced separators in $G$.
Using the unbreakability of $Z$ we show that 
these two sets must be closely aligned: namely,
every connected component of $G-X$ contains at most $p$ vertices from $Z$ (see \Cref{lean:lean-vs-clique} for a precise statement with additional technical assumptions).
This turns out sufficient for our purposes.

We compute the graph $H$ in the same way as before (see \Cref{fig:truncate}) but this time in the second step we contract all edges between any two heavy $T$-paths that are disjoint from $Z$.
Let $R \sub V(H)$ comprise these vertices whose branch sets in $G$ are disjoint from $X$.
The ``alignment property'' of $X$ and $Z$ implies that $\tw(H[R]) \le p$ (see
\Cref{lem:lean:edge-rooted}).
As in the preliminary construction, this allows us to prove that a minor model of a large apex grid in $H$ can be turned into a minor model of a (slightly smaller but still sufficiently large) apex grid in $\torso(G,X)$ (see \Cref{lean:vc-rooted-free}).
Consequently, the apices of $\torso(G,X)$ are translated into apices of $H$:
the image of $A_X$ forms a vertex set in $H$ whose removal makes the graph $\agrid{q}$-free for  $q = 4p^2$. 
So we arrive at the same situation as before and we can again take advantage of \Cref{lem:radius:apex-detection}.
After at most $p$ applications of the procedure from \Cref{lem:radius:apex-detection}, it must produce a balanced separator made of $T$-paths, which concludes the proof sketch of the main theorem.

\section{Preliminaries}
\label{sec:prelim}

All logarithms in this paper are binary and all the presented algorithms are deterministic.
We use notation $[n] = \{1,2,\dots, n\}$. 
A \coldef{weighted graph} is a graph with positive weights on edges in which the length of a path refers to the sum of weights of its edges.

Since graphs excluding a fixed minor are sparse (see \Cref{lem:prelim:sparse}), we do not separately analyze the running time factors depending on the number of edges.
For simplicity, we refer to the combined number of vertices and edges as the \coldef{size} of a graph.

The \coldef{diameter} of a graph $G$, denoted $\diam(G)$, is the maximum distance between a pair of vertices, where distance refers to the minimum number of edges on a path connecting them.
The \coldef{radius} of a graph $G$ is defined as $\rad(G) = \min_{v \in V(G)} \max_{w \in V(G)} \mathrm{dist}(v,w)$.
It holds that $\diam(G) \le 2\cdot \rad(G)$.

For a rooted tree $T$ any ancestor-descendant path in $T$ is called 
a \coldef{$T$-path}.

\begin{lemma}[Heavy-light partition \cite{sleator81}]
\label{lem:prelim:heavy-light0edges}
    There is a linear-time algorithm that, given a rooted tree $T$, 
    partitions $E(T)$ into sets $H, L$ such that $H$ is a union of vertex-disjoint $T$-paths and any $T$-path contains at most $\log |V(T)|$ edges from $L$.
\end{lemma}

Observe that contracting all the edges in $H$ yields a graph of logarithmic radius.
For a graph $G$ and partition $\pcal$ of $V(G)$, the \coldef{quotient graph} $G / \pcal$ is obtained from $G$ by contracting each part of $\pcal$ into a single vertex.

\begin{corollary}
\label{lem:prelim:heavy-light}
    There is a linear-time algorithm that, given a graph $G$ with a spanning tree $T$, 
    outputs a partition $\pcal$ of $V(G)$ such that each $P \in \pcal$ corresponds to some $T$-path and the quotient graph $G / \pcal$ has radius at most $\log |V(G)|$.
\end{corollary}

\subsection{Hierarchical decompositions}

We formalize the properties of  graph decompositions that are being constructed in this work.
For legibility, in the next two definitions we use notation $U_t,S_t$ for $U(t), S(t)$.

\begin{definition}
\label{def:hierarchical}
A \coldef{hierarchical decomposition} of a connected graph $G$ is a triple $(T,U,S)$ where $T$ is a rooted tree, $U,S$ are functions $V(T) \to 2^{V(G)}$,
 and the following conditions hold:
\begin{enumerate}
    \item $U_r = V(G)$ for the root $r$ of $T$,
    \item for each $t \in V(T)$ the graph $G[U_t]$ is connected and $S_t \sub U_t$,
    \item for each $t \in V(T)$ and every connected component $C$ of $G[U_t] - S_t$ there is a child $y$ of $t$ with $U_{y} = V(C)$.
    The children of $t$ are in 1-1 correspondence with the components of $G[U_t] - S_t$.
\end{enumerate}
The {\em depth} of the decomposition refers to the depth of the tree $T$.
\end{definition}

Since the sets $U_t$ are disjoint in each level of the tree $T$, a hierarchical decomposition of depth $d$ can be stored in space $\Oh(nd)$ for an $n$-vertex graph. 

\begin{definition}
\label{def:spd}
A \coldef{shortest path decomposition} (SPD) of a connected weighted graph $G$ is a hierarchical decomposition $(T,U,S)$ equipped with  a family of paths $(P_t)_{t \in V(T)}$
such that for every $t \in V(T)$ we have $S_t = V(P_t)$ and $P_t$ is a shortest path in $G[U_t]$.
\end{definition}

\subsection{Tree decompositions}

A~\coldef{tree decomposition} of a~graph $G$ is a~pair $(T, \chi)$, where $T$ is a~tree and $\chi \,\colon\, V(T) \to 2^{V(G)}$ (a mapping of nodes of $T$ to sets of vertices, called \coldef{bags}), with the properties: (i) each vertex of $G$ belongs to a~non-empty set of bags inducing a~connected subtree of $T$, and (ii) for each edge of $G$, both of its endpoints belong together to some bag $\chi(t)$.
The \coldef{width} of the tree decomposition is the maximum cardinality of any bag, minus $1$.
The \coldef{treewidth} of $G$, denoted $\tw(G)$, is the minimum possible width of a~tree decomposition of $G$.
We refer to the sets $\{\chi(u) \cap \chi(v) \mid uv \in E(T)\}$ as the \coldef{adhesion} of $(T,\chi)$.

\begin{definition}[$p$-adhesive set]
    A vertex set $X$ in a graph $G$ is called \coldef{$p$-adhesive} if for every connected component $C$ of $G-X$ it holds that $|N_G(C)| \le p$.
\end{definition}

Note that if every adhesion of $(T,\chi)$ has size at most $p$, then every bag of $(T,\chi)$ is $p$-adhesive.

For $X \sub V(G)$ we construct the graph \coldef{$\torso(G,X)$} on vertex set $X$ by taking $G$ and replacing each connected component $C$ of $G-X$ with a clique on $N_G(C)$.

Let \grid{t} denote the $t \times t$-grid and \agrid{t} be obtained from \grid{t} by insertion of a universal vertex adjacent to every other vertex.

\begin{lemma}[{\cite[Corollary 89]{bodlaender1998partial}}]
\label{lem:prelim:grid}
    For every $t\ge 2$ it holds that $\tw(\grid{t}) = t$. 
\end{lemma}

For a graph $G$, a weight function $w \colon V(G) \to \rr_+$, and $\alpha \in (0,1)$ we say that $X$ is an \coldef{$\alpha$-balanced separator} in $G$ if for every connected component $C$ of $G-X$ we have $w(V(C)) \le \alpha\cdot w(V(G))$. When a weight function is unspecified, we assign each vertex a unit weight on default. 
\begin{lemma}[Centroid bag {\cite[Lemma 7.19]{cygan2015parameterized}}]
\label{lem:prelim:central-bag}
    Let $(T,\chi)$ be a tree decomposition of a graph $G$ with positive vertex weights.
    Then there exists $t \in V(T)$ such that $\chi(t)$ is a \balsep 1 2 in $G$.
    Moreover, such $t$ can be found in time linear in the size of $G$ and $(T,\chi)$.
\end{lemma}

\subsection{Graph minors}
\label{sec:prelim:minors}

A \coldef{minor model} of $H$ in $G$ is a function $\pi \colon V(H) \to 2^{V(G)}$ such that for each $v \in V(H)$ the graph $G[\pi(v)]$ is connected, the sets $\pi(u),\pi(v)$ are disjoint for $u\ne v$, and $uv \in E(H)$ implies that $\pi(u),\pi(v)$ are adjacent in $G$.
In a \coldef{contraction model} we additionally require that the sets $\pi(v)$ partition $V(G)$ and  $\pi(u),\pi(v)$ are adjacent in $G$ if and only if $uv \in E(H)$.

For a minor model $\pi$, we define the function $\piback \colon 2^{V(G)} \to 2^{V(H)}$ as $\piback(X) = \{v \in V(H) \mid \pi(v) \cap X \ne \emptyset\}$.

\begin{remark}
\label{remark:minors}
We introduce the following convention for working with a minor model $\pi \colon V(H) \to 2^{V(G)}$.
For $U \sub V(H)$ we write $\pi(U)$ for $\bigcup_{u \in U} \pi(u) \sub V(G)$ and $\pi[U]$ for the family of sets $\{\pi(u) \mid u \in U\}$.
\end{remark}

For graphs $G,H$ we say that $G$ is \coldef{$H$-free} if $H$ does not appear in $G$ as a minor.
A vertex set $A \sub V(G)$ is called an \coldef{$H$-deletion set} in $G$ if $G-A$ is $H$-free.

We summon the excluded grid minor theorem and the local treewidth property with optimized bounds from \cite{GorskySTW26}.

\begin{theorem}[Excluded grid minor {\cite[Theorem 1.1]{GorskySTW26}}]
\label{thm:prelim:grid-tw}
There is a polynomial function $f_{\ref{thm:prelim:grid-tw}}$ so that for every graph $H$ on $h > 1$ vertices and $t > 1$, if a graph $G$ is both $H$-free and \grid{t}-free, then
$\tw(G) \le t \cdot f_{\ref{thm:prelim:grid-tw}}(h)$.
\end{theorem}

\begin{theorem}[Local treewidth property {\cite[Theorem 1.3]{GorskySTW26}}]
\label{thm:prelim:apex-tw}
There is a polynomial function $f_{\ref{thm:prelim:apex-tw}}$ so that for every $p,r > 1$, if a connected graph $G$ is \agrid{p}-free and has diameter $r$, then $\tw(G) \le r \cdot f_{\ref{thm:prelim:apex-tw}}(p)$.
\end{theorem}

In fact, both bounds have low-polynomial factors at $t$ and $r$ and a high-polynomial additive term.
As we do not aim to optimize polynomial factors depending on size of the excluded minor, we have only stated these theorems in the most compact forms.

We state the polynomial GMST without delving into any of its technicalities, as we will only need one corollary from it.
For a good exposition of the notion of a \coldef{near-embedding} or related concepts, we refer to \cite{DujmovicMR17, gorsky2025polynomialboundsgraphminor}.

\begin{theorem}[Polynomial Graph Minor Structure Theorem {\cite[Theorem 1.1]{gorsky2025polynomialboundsgraphminor}}]
\label{thm:prelim:gmst}
    There is a function $\fref{thm:prelim:gmst}(h) \in \Oh(h^{2300})$ 
    such that every $K_h$-free graph $G$ admits a tree decomposition $(T,\chi)$ with adhesion size bound $\fref{thm:prelim:gmst}(h)$ so that for each $t \in V(T)$ the graph $\torso(G,\chi(t))$ is $\fref{thm:prelim:gmst}(h)$-near-embeddable.
\end{theorem}

Here is the only fact about near-embeddings that we use.
It follows from arguments in \cite{DujmovicMR17, Grohe03} and we provide a proof in \Cref{sec:appen:apex}.
This fact was also observed in {\cite[Theorem VI.1]{CohenAddadLPP23}} but without an explicit bound on the size of the excluded apex grid.

\begin{restatable}[No apices $\to$ no large apex grid minor]{lemma}{lemApex}
\label{lem:prelim:almost-embed-apex-free}
    There is a function $\fref{lem:prelim:almost-embed-apex-free}(k) \in \Oh(k^3)$ such that every
     $k$-near-embeddable graph without apices is $\agrid{\fref{lem:prelim:almost-embed-apex-free}(k)}$-free.
\end{restatable}

We also make note of the fact that minor-free graphs are sparse.

\begin{lemma}[{\cite{Kostochka84,Thomason01}}]
\label{lem:prelim:sparse}
There is an absolute constant $C$ such that every $n$-vertex $K_h$-free graph has at most $C h\sqrt{\log h}\cdot n$ edges.
\end{lemma}

\subsection{Algorithmic tools}

As we will work in the regime of logarithmic treewidth, we need a treewidth approximation algorithm with polynomial dependence on treewidth in the running time.

\begin{theorem}[{\cite[Theorem 1.1]{FominLSPW18}}] 
\label{thm:prelim:treewidth}
    There exists a constant $c_{\ref{thm:prelim:treewidth}}$ and an algorithm that, given an $n$-vertex graph $G$ and positive integer $t$, runs in time $\Oh(t^7\cdot n\log n)$ and either returns a tree decomposition of $G$ of width $\le c_{\ref{thm:prelim:treewidth}}\cdot t^2$ or concludes that $\tw(G) > t$.
\end{theorem}

We will need a near-linear algorithm to compute a small balanced separator.
There are several results of this kind~\cite{Brandt17,Anand25,Belbasi21,FominLSPW18}
but none of them can be invoked in our setup as a black box.
The following theorem has been stated only with a polynomial running time bound and we justify in \Cref{sec:appen:balanced} that it indeed works in linear time.

\begin{restatable}[{\cite[Theorem 5.7]{feige2006finding}}]{theorem}{thmBalSep}
\label{thm:prelim:balanced-sep}
There is an algorithm that, given an $n$-vertex $m$-edge connected graph $G$, positive integer $k$, and precision parameter $\eps \in (0, \frac 1 3)$, runs in time $2^{\Oh(k \log (k/ \eps) + k/\eps)}(n+m)$ and either returns a $(\frac 2 3 + \eps)$-balanced separator in $G$ of size $\le k$ or reports that $G$ admits no $\frac 2 3$-balanced separator of size $\le k$.
\end{restatable}

\subsection{Unbreakability}

Let $G$ be a graph and $L,R \sub V(G)$.
We say that $(L,R)$ is a \emph{vertex cut} if $L \cup R = V(G)$ and
 there are no edges between $L \sm R$ and $R \sm L$.
 The \emph{order} of a vertex cut $(L,R)$ is defined as $|L \cap R|$.
A vertex set $Z$ in a graph $G$ is called \coldef{$(r,k)$-unbreakable} if there is no vertex cut $(L,R)$ of order $\le k$ such that $|L \cap Z| > r$ and $|R \cap Z| > r$.

We remark that 
$\pm 1$ differences occur in the definition of $(r,k)$-unbreakability across the literature. We decided to follow the convention from \cite{CyganLPPS14}.

The next theorem follows from a stronger result about {\em $k$-lean decompositions}. This concrete statement is obtained by using parameter $k+1$ in \cite{Korhonen25}. 

\begin{theorem}[{\cite[Theorem 1.2]{Korhonen25}}]
\label{thm:prelim:lean}
There is an algorithm that, given an $n$-vertex $m$-edge graph $G$ and positive integer $k$, in time $k^{\Oh(k^2)}n + \Oh(m)$ returns a tree decomposition $(T,\chi)$ of $G$ such that:
\begin{enumerate}
    \item for every $t \in V(T)$ the set $\chi(t)$ is $(k,k)$-unbreakable in $G$,
    \item every adhesion of $(T,\chi)$ has size at most $k$.
\end{enumerate}
\end{theorem}

In fact, we will not need a full unbreakable decomposition but only its centroid bag.
The next fact follows from the theorem above and \Cref{lem:prelim:central-bag}.

\begin{corollary}
\label{cor:prelim:lean-central}
There is an algorithm that, given an $n$-vertex $m$-edge graph $G$ and positive integer $k$, in time $k^{\Oh(k^2)}n + \Oh(m)$ returns a set $Z \sub V(G)$ such that:
\begin{enumerate}
    \item $Z$ is a \balsep 1 2 in $G$,
    \item $Z$ is $k$-adhesive in $G$,
    \item $Z$ is $(k,k)$-unbreakable in $G$.
\end{enumerate}
\end{corollary}

\subsection{Secret-guessing game}

We formalize the game discussed in \Cref{sec:overview:secret}.

\begin{definition}[Oracle with a secret set]
    Consider a function $h \colon 2^{[\ell]} \to \{0,1\}$ accessible via an oracle.
    For a non-empty set $I \sub [\ell]$ we say that $h$ {\em obeys} $I$ if it satisfies:
    \begin{itemize}
        \item $h(S) = 1$ for every $S \sub [\ell]$ satisfying $I \sub S$,
        \item $h(S) = 0$ for every $S \sub [\ell]$ satisfying $I \cap S = \emptyset$.
    \end{itemize}
    For other sets $S$ the value of $h(S)$ may  be either 0 or 1.
    For a sequence $\scal$ of {\em queries} $S_1,\dots,S_t$, where $S_j \sub [\ell]$ for each $j \in [t]$, its {\em answer vector} is the Boolean vector $(h(S_1),\dots,h(S_t))$.
\end{definition}

Our goal is to ask a small number of queries to the oracle and, based on its answers, compute a small set containing at least one secret, that is, an element from $I$.
This task is delegated to two algorithms: the first one prepares the sequence of queries to be supplied to the oracle, and the second one {\em decodes} the oracle's answers. 

\begin{restatable}[Strategy for querying the oracle {\cite[Theorem 2.4]{razborov2005guessing}}]{theorem}{thmSecret}
\label{thm:secret}
    There exists a pair of algorithms $\acal, \bcal$ with the following specification.
    
    The algorithm $\acal$, given integers  $\ell,k \in \nn_+$ runs in time $2^{\Oh(k)}\cdot \ell\log^2 \ell \log\log \ell$, and outputs a sequence $\scal$ of $2^{\Oh(k)}\log \ell$ queries to the oracle $h$ on the ground set $[\ell]$ that obeys an (unknown) non-empty set $I \sub [\ell]$ of size $\le k$.

    The algorithm $\bcal$ is given integers  $\ell,k \in \nn_+$ and the answer vector of the oracle $h$ for the sequence $\scal$ provided by $\acal$.
    Then it runs in time 
    $2^{\Oh(k^2)}\log^2 \ell$ and outputs a set $J \sub [\ell]$ of size $\le k$ that is guaranteed to intersect $I$.
    The running time bound holds for every input vector of the required length, even if it is not a correct answer vector.
\end{restatable}

The concrete statement in \cite{razborov2005guessing} is slightly different in output specification and it does not estimate the running time of the algorithm $\acal$, just the number of queries.
We discuss these discrepancies in \Cref{sec:appen:secret}.

\section{Small number of apices}
\label{sec:radius}

This section is devoted to a proof of \Cref{lem:radius:apex-detection}.
We first translate the abstract protocol from \Cref{thm:secret} to the setting  with an oracle implemented by an algorithm approximating treewidth of a subgraph.
We show that under a sufficient separation property one can efficiently detect one of the sought indices.
The constant $c_{\ref{thm:prelim:treewidth}}$ below originates from {\Cref{thm:prelim:treewidth}}.

\begin{lemma}[Treewidth testing protocol]
\label{lem:radius:tw-secret}
    Let $t,k$ be positive integers, $H$ be an $n$-sized graph,  and ${\cal U} = (U_1,\dots,U_\ell)$ be a sequence of non-empty disjoint subsets of $V(H)$.
    For $S \sub [\ell]$ define $H_S = H\left[\bigcup_{j \in S} U_j\right]$.
    Assume there exists a set $I \sub [\ell]$ of size in $[1,k]$ with the following property:
    \begin{itemize}
        \item $\tw(H_S) \le t$ \quad\quad\quad if $I \cap S = \emptyset$,
        \item $\tw(H_S) > c_{\ref{thm:prelim:treewidth}} \cdot t^2$ \,\, if $I \sub S$.
    \end{itemize}
    Given $(H,{\cal U},t,k)$ one can, in time
    \[2^{\Oh(k)}t^7\cdot n\log^3n  + 2^{\Oh(k^2)}\cdot\log^2 n  ,\] 
    compute a set $J \sub [\ell]$ of size $\le k$ that is guaranteed to intersect $I$.
    If such a set $I$ does not exist, then the algorithm outputs a set $J$ of size $\le k$ without any guarantees.
\end{lemma}
\begin{proof}
    We define a function  $h \colon 2^{[\ell]} \to \{0,1\}$ by implementing an oracle computing $h(S)$.
    Given $S \sub [\ell]$ we run the algorithm from \Cref{thm:prelim:treewidth} on $H_{S}$ with parameter $t$. 
    Depending on the outcome, we set:
    \begin{itemize}
        \item $h(S) = 1$ if we have received outcome $\tw(H_{S}) > t$.
        \item $h(S) = 0$ if we have obtained a tree decomposition certifying that $\tw(H_{S}) \le c_{\ref{thm:prelim:treewidth}} \cdot t^2$.
    \end{itemize}
    
    Since the sets in ${\cal U}$ are non-empty and disjoint we have $\ell \le n$ and we can construct the graph $H_S$ in linear time.
    Hence a single call takes time $\Oh(t^7n\log n)$.

     We claim that, provided the set $I$ exists, the function $h$ obeys $I$.
    Indeed, if $I \cap S = \emptyset$ then  $\tw(H_{S}) \le t$ so it must be $h(S)=0$.
    On the other hand, if $I \sub S$ then  $\tw(H_{S}) > c_{\ref{thm:prelim:treewidth}} \cdot t^2$ so it must be $h(S)=1$.

    We run the algorithm $\acal$ from \Cref{thm:secret} to construct a sequence $\scal = (S_1,\dots,S_s)$ where $s = 2^{\Oh(k)}\log \ell$ and $S_j \sub [\ell]$ for each $j \in [s]$.
    This takes time $2^{\Oh(k)}\ell\log^3\ell$  where $\ell \le n$ and $\log\log \ell$ is upper bounded by $\Oh(\log \ell)$.
    Then we compute the answer vector $(h(S_1),\dots,h(S_s))$ in  time $2^{\Oh(k)}t^7n\log^2n$. 
    
    Next, we execute the algorithm $\bcal$ from \Cref{thm:secret} to process the answer vector in time $2^{\Oh(k^2)}\log^2 \ell$.
    As long as the set $I$ exists, $\bcal$  outputs a set $J \sub [\ell]$ of size $\le k$  guaranteed to intersect $I$.
    If the set $I$ does not exist, then $\bcal$ might either output some arbitrary set $J$ of size $\le k$ or report a failure due to an unsatisfied assumption.
    In the latter case we return $J = \emptyset$.
\end{proof}

The next lemma will be used to justify the required separation property.
We show that in an apex-minor-free graph, the existence of a treewidth modulator of small induced radius entails a global treewidth bound.
The notion of a {\em rooted minor} appearing in this proof is discussed in more detail in \Cref{sec:rooted}.

\begin{lemma}[Shallow treewidth modulator]
\label{lem:radius:gluing}
Let $r,w,q$ be positive integers, $J$ be a graph, and $B \sub V(J)$.
Suppose that:
\begin{itemize}
    \item $J$ is \agrid{q}-free,
    \item $\tw(J-B) \le w$,
    \item $\rad(J[B])\le r$.
\end{itemize}
Then 
\[\tw(J) \le r w \cdot f_{\ref{lem:radius:gluing}}(q)\]
where $f_{\ref{lem:radius:gluing}}$ is a polynomial function.
\end{lemma}
\begin{proof}
Denote $s = 2r \cdot f_{\ref{thm:prelim:apex-tw}} (q)+1$.
By \Cref{thm:prelim:apex-tw}, every \agrid{q}-free graph of radius $\le r$ has treewidth at most $s-1$ so it cannot contain \grid{s} as a minor (\Cref{lem:prelim:grid}).

We claim that $J$ does not admit a minor model of \grid{s} in which every branch set intersects $B$.
Suppose otherwise and consider a hypothetical minor model $\pi$ of \grid{s} rooted at $B$.
Consider a subgraph $J'$ of $J$ induced by $\pi(V(\grid{s})) \cup B$.
Obtain a graph $Y$ from $J'$ by contracting each branch set into a single vertex.
Every vertex of $Y$ either represents a branch set meeting
$B$ or is an uncontracted vertex of $B$.  The image of a depth-$r$
spanning tree of $J[B]$ forms a spanning subgraph of $Y$ of radius $\le r$.
We have thus obtained a \agrid{q}-free graph of radius $\le r$ containing $\grid{s}$ as a subgraph, which is impossible as noted above.
See \Cref{fig:radius:gluing} for an illustration.

\begin{figure}[t]
    \centering
    \includegraphics[width=0.7\textwidth]{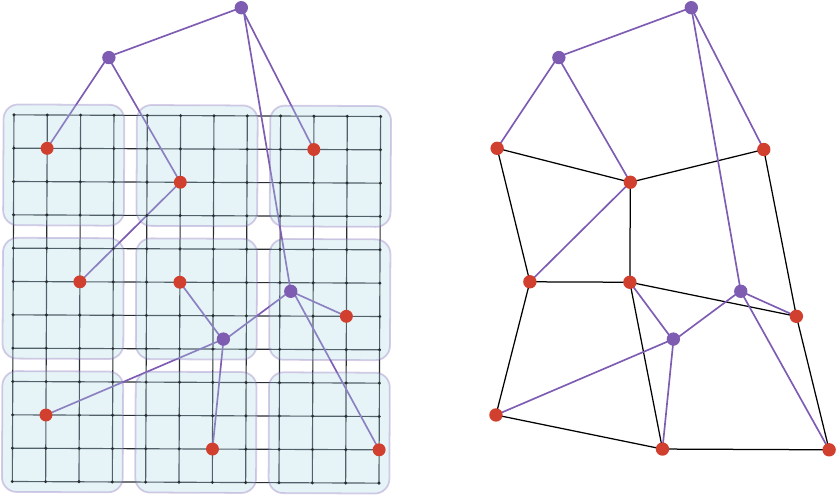}
    \caption{Illustration to the proof of \Cref{lem:radius:gluing} with $s=w=3$.
    If $J$ contains a minor model of a $s(w+1)$-side grid then every subgrid of side $w+1$ must contain a vertex from $B$ in some branch set (marked in red).
    This gives a $B$-rooted minor model of $\grid{s}$.
    Using a depth-$r$ spanning tree of $J[B]$ (drawn in purple), we can construct a minor of $J$ which has radius $\le r$ and contains $\grid{s}$ as a subgraph.
    By the choice of $s$ in the proof, this contradicts the local treewidth property of apex-minor-free graphs.
    }
    \label{fig:radius:gluing}
\end{figure}

Set $g = s(w+1)$.
Suppose that $J$ admits a \grid{g}-minor model.
Partition its grid into $s^2$
subgrids of side $w+1$.  Each block must have a branch set meeting
$B$, since otherwise the whole block would be a grid minor of $J-B$
and have treewidth larger than $w$, contradicting the assumption.
Therefore, by contracting each subgrid into a single vertex we obtain a $B$-rooted minor model of \grid{s}, which has been ruled out.
Consequently, $J$ is both \grid{g}-free and \agrid{q}-free, so by \Cref{thm:prelim:grid-tw} its treewidth is bounded by $g \cdot f_{\ref{thm:prelim:grid-tw}} (q^2+1)$.
\end{proof}

We now use the two preceding lemmas to process a graph which is almost $\agrid{q}$-free.
The first outcome is a tree decomposition of small width, which yields a small balanced separator.
The second outcome is a small vertex set containing at least one apex.
In further application, the diameter $d$ will be logarithmic in the graph size, so all the dependencies on $d$ must be polynomial.

The sketch of this proof is discussed in \Cref{sec:overview:apices} and depicted on Figures~\ref{fig:separate} and~\ref{fig:progress}.

\propRadius*
\begin{proof}
    Denote 
    \[ t_1 = 2d\cdot f_{\ref{thm:prelim:apex-tw}} (q),\quad t_2 = c_{\ref{thm:prelim:treewidth}} \cdot t_1^2,\quad t_3 = d\cdot t_2 \cdot f_{\ref{lem:radius:gluing}}(q) + q.\]
    Note that $d$ appears in $t_3$ with exponent three.
    We first specify the algorithm and then advocate for its correctness.
    \begin{enumerate}
        \item Run the algorithm from \Cref{thm:prelim:treewidth} with $t = t_3$.
        If it returns a tree decomposition of $H$ of width $\le c_{\ref{thm:prelim:treewidth}} \cdot t_3^2 \in d^6 \cdot \poly(q)$, then we have reached the first allowed outcome and we terminate the algorithm.
        Otherwise we know that $\tw(H) > t_3$.
        \item Compute a BFS tree $R$ of $H$ starting from an arbitrary vertex.
        The tree $R$ has depth at most $\diam(H) \le d$.
        \item Let $Y_0$ be the singleton set containing the root of the tree $R$.
        Repeat the following for $i$ from 0 to $qd-1$.
        \begin{enumerate}
            \item Let $R^i_1,\dots, R^i_\ell$ be the connected components of $R - Y_i$ and let ${\cal U}_i = (V(R^i_1),\dots,V(R^i_\ell))$.
            \item Execute the algorithm from \Cref{lem:radius:tw-secret} for the graph $H$, sequence ${\cal U}_i$, $t = t_1$, and $k = q$.
            \item Let $J \sub [\ell]$ be the returned set of size $\le q$.
            Construct the set $Y_{i+1}$ as the union of $Y_i$ and all the roots from the trees $R^i_j$ over $j \in J$. 
        \end{enumerate}
        \item Output the set $Y_{qd}$.
    \end{enumerate}

\paragraph{Correctness.}
Suppose that the algorithm has not terminated in step (1).
This means that $A \ne \emptyset$ because otherwise $H$ would be \agrid{q}-free implying that $\tw(H) \le t_1 < t_3$ by \Cref{thm:prelim:apex-tw}.

In each iteration $|Y_i|$ grows by at most $q$ so  $|Y_{qd}| \le 1+dq^2$.
It remains to prove that $Y_{qd} \cap A \ne \emptyset$.
To this end, we will show that as long as $Y_{i} \cap A = \emptyset$
then the assumptions of \Cref{lem:radius:tw-secret} are satisfied and we ``move closer'' to some vertex from $A$.
We first show that when $S \sub {\cal U}_i$ does not hit $A$ then it induces a subgraph of low treewidth. 

\begin{claim}\label{clain:radius:small-tw} 
    Consider iteration $i \ge 0$.
    Suppose that $Y_i \cap A = \emptyset$ and let $S \sub {\cal U}_i$ be such that $\br{\bigcup_{C\in S} C} \cap A = \emptyset$.
    Then 
    \[ \tw\br{H\brq{\bigcup_{C\in S} C}} \le t_1.\]
\end{claim}
\begin{innerproof}
    Consider the subgraph $H'$ of $H$ induced by $Y_i \cup \bigcup_{C\in S} C$.
    Note that $H\brq{\bigcup_{C\in S} C}$ is a subgraph of $H'$ so it suffices to show the treewidth bound for $H'$.
    The set $V(H')$ is ancestor-closed in $R$, so the radius of $H'$ is at most $d$.
    By the assumption $V(H')$ is disjoint from $A$, so $H'$ is \agrid{q}-free.
    We get $\tw(H') \le  2d\cdot \fref{thm:prelim:apex-tw} (q) = t_1$ from \Cref{thm:prelim:apex-tw}.
\end{innerproof}

Next, we show that when $S \sub {\cal U}_i$ covers all of $A$ then it induces a subgraph of large treewidth. 
Here we exploit the assumption that we have not terminated in step (1) which implies that $\tw(H) > t_3$.

\begin{claim}\label{clain:radius:big-tw}
    Assume that $\tw(H) > t_3$.
    Consider iteration $i \ge 0$.
    Suppose that $Y_i \cap A = \emptyset$ and let $S \sub {\cal U}_i$ be such that $A \sub \bigcup_{C\in S} C$.
    Then
    \[ \tw\br{H\brq{\bigcup_{C\in S} C}} > t_2.\]
\end{claim}
\begin{innerproof}
    Let $B = Y_i \cup \bigcup_{C\not\in S} C$ (the complement of the vertex set in question) and $J = H -A$.
    Note that $B \cap A = \emptyset$ so $J[B] = H[B]$.
    Also, recall that $J$ is \agrid{q}-free.

    Suppose that the claim does not hold.
    Then $\tw(J-B) \le \tw(H-B) \le t_2$ and $\rad(J[B]) = \rad(H[B]) \le d$.
    From \Cref{lem:radius:gluing} we infer that $\tw(J) \le d\cdot t_2 \cdot f_{\ref{lem:radius:gluing}}(q)$.
    Since $\tw(H) \le \tw(J) + |A| \le d\cdot t_2 \cdot f_{\ref{lem:radius:gluing}}(q) + q = t_3$, we have reached a contradiction.
\end{innerproof}

We define a potential function $\Phi_i$ measuring the sum of distances from vertices in $A$ to the currently explored region $Y_i$.
More precisely, $\Phi_i := \sum_{a\in A} d_R(a,Y_i)$.

\begin{claim}
    Assume that $\tw(H) > t_3$.
    Consider iteration $i \ge 0$ and
    suppose that $Y_{i} \cap A = \emptyset$.
    Then $\Phi_{i+1} < \Phi_i$.
\end{claim}
\begin{innerproof}
    Let $\ell = |{\cal U}_i|$ and $I \sub [\ell]$ comprise these indices $j$ for which $V(R^i_j) \cap A \ne \emptyset$.
    We have $|I| \le q$.
    The assumptions of both Claims \ref{clain:radius:small-tw} and \ref{clain:radius:big-tw} are satisfied,
    so we can separate sets  $S \sub [\ell] \sm I$ from $S \supseteq I$ by inspecting treewidth of the graph induced by $\bigcup_{j\in S} V(R^i_j)$; in the first case it is $\le t_1$ and in the second case it is $> t_2$.     
    Since $t_2 = c_{\ref{thm:prelim:treewidth}} \cdot t_1^2$,
    the specification of \Cref{lem:radius:tw-secret} is satisfied for $t = t_1$.
    The returned set $J \sub [\ell]$ is guaranteed to intersect $I$.
    Therefore, there exist $j \in I \cap J$ and $v \in A \cap V(R^i_j)$.
    The set $Y_{i+1}$ contains the root of the subtree $R^i_j$ so the distance along $R$ from $v$ to $Y_{i+1}$ drops, compared to $d_R(v,Y_i)$.
    Hence $\Phi_{i+1} < \Phi_i$.
\end{innerproof}

Initially, we have $\Phi_0 \le |A|d \le qd$.
In each iteration $i$, if $Y_i$ does not already intersect $A$, then $\Phi_{i+1} < \Phi_i$.
But if $Y_i \cap A = \emptyset$ in every iteration, then after $qd$ iterations $\Phi_i$ drops to 0, meaning that $A \sub Y_{qd}$.
Recall that reaching step (2) ensures $A \ne \emptyset$.
This leads to $A \cap Y_{qd} \ne \emptyset$ and concludes the correctness proof.

\paragraph{Running time.} 
In step (1) we run the algorithm from \Cref{thm:prelim:treewidth} with $t = d^3 \cdot \poly(q)$ which gives running time $d^{21}\cdot \poly(q) \cdot n\log n$.
The $\poly(q)$ factor is being subsumed by $2^{\Oh(q^2)}$.
In step (3) we execute the algorithm from \Cref{lem:radius:tw-secret} with $t = d \cdot \poly(q)$ and $k=q$, which gives
$2^{\Oh(q)}d^7\cdot n\log^3n + 2^{\Oh(q^2)}\log^2 n$.
This step is repeated $dq$ times, which turns $d^7$ into $d^8$.
The three listed summands are upper bounded by the stated running time bound. 
\end{proof}

\section{General case}
\label{sec:general}

We move on to the proof of the general decomposition theorem.
We follow the sketch from \Cref{sec:overview:general} and reduce the general case to \Cref{lem:radius:apex-detection}.
First, we need to prepare several lemmas to process minor models and unbreakable sets. 

\subsection{Rooted minors}
\label{sec:rooted}

We will use three special kinds of minor models that obey certain conditions with respect to a given vertex set $X$.
The first one has been studied in several contexts~\cite{marx2017rooted, sau2025parameterizing, protopapas26} but
we are not aware of any work considering the remaining two kinds.
Below we employ the notation introduced in \Cref{sec:prelim:minors}.

\begin{definition}
    For a graph $G$ and $X \sub V(G)$ we say that $H$ is an:
    \begin{enumerate}
        \item \coldef{$X$-rooted minor} of $G$ if it has a minor model $\pi$ for which $\piback(X) = V(H)$;
        \item \coldef{$X$-edge-rooted minor} of $G$ if it has a minor model $\pi$ in which 
        $\piback(X)$ forms a vertex cover in $H$;
        \item \coldef{$(X,\ell)$-tw-rooted minor} of $G$ if it has a minor model $\pi$ in which $H - \piback(X)$ has treewidth at most $\ell$.
    \end{enumerate}
\end{definition}

We make note of three simple facts about minor models.

\begin{lemma}\label{lem:prelim:rooted-torso}
    If $H$ is an $X$-rooted minor of $G$ then $H$ is a minor of $\torso(G,X)$.
\end{lemma}
\begin{proof}
    Let $\pi$ be the $X$-rooted minor model of $H$ in $G$.
    For each $h \in V(H)$, we define $\pi_X(h) = \pi(h) \cap X$.
    We check that $\pi_X$ is a minor model of $H$ in $\torso(G,X)$.
    Each set $\pi_X(h)$ is non-empty due to $X$-rooted property and it is connected because for each $u,v \in X$ every $(u,v)$-path with internal vertices disjoint from $X$ is mapped to edge $uv$ in $\torso(G,X)$.
    By the same argument, adjacency of $\pi(h), \pi(j)$ entails adjacency of $\pi_X(h), \pi_X(j)$.
\end{proof}

\begin{lemma}\label{lem:prelim:vc-rooted-property}
    If $H$ is an $(X,\ell)$-tw-rooted minor of $G$ and $J$ is a minor of $H$ then $J$ is a $(X,\ell)$-tw-rooted minor of $G$.
\end{lemma}
\begin{proof}
    Let $\pi_H,\pi_J$ be the corresponding minor models of $H$ and $J$.
    We define the minor model $\pi$ of $J$ in $G$ as $\pi(j) = \bigcup_{h \in \pi_J(j)} \pi_H(h)$.
    For $R = V(J) \sm \piback(X)$
    we have $\pi_J(R) \sub V(H) \sm \piback_H(X)$.
    Hence $J - \piback(X)$ is a minor of $H - \piback_H(X)$.
    It follows that $\tw(J - \piback(X)) \le \tw(H - \piback_H(X)) \le \ell$.
\end{proof}

\begin{lemma}\label{lem:prelim:adhesive-remains}
    Let $X$ be a $p$-adhesive vertex set in a graph $G$ and let $\pi$ be a minor model of some graph $H$ in~$G$.
    Then $\piback(X)$ is $p$-adhesive in $H$.
\end{lemma}
\begin{proof}
    Let $C$ be a connected component of $H - \piback(X)$.
    Then $\pi(C)$ is contained in some connected component $D$ of $G - X$.
    For every $v \in N_H(C)$ the set $\pi(v)$ intersects $X$ and is adjacent to a vertex in $D$ hence $\pi(v)$ intersects $N_G(D)$.
    We have $|N_G(D)| \le p$ and the disjointness of branch sets implies $|N_H(C)| \le p$.
\end{proof}

The reason to introduce the tw-rooted minors is that they allow us to control the size of the largest apex grid minor.

\begin{lemma}[Tw-rooted minor $\to$ apex-minor-free]
\label{lean:vc-rooted-free}
    Let $p,\ell$ be positive integers, $G,H$ be graphs and $X \sub V(G)$.
    Suppose that:
    \begin{itemize}
        \item $X$ is $p$-adhesive in $G$,
        \item $\torso(G,X)$ is $\agrid{p}$-free,
        \item $H$ is an $(X,\ell)$-tw-rooted minor of $G$.
    \end{itemize}
    Then $H$ is $\agrid{4p\ell}$-free.
\end{lemma}
\begin{proof}
    Suppose the lemma does not hold.
    Then, by \Cref{lem:prelim:vc-rooted-property}, the apex grid $\agrid{4p\ell}$ is an $(X,\ell)$-tw-rooted minor of $G$.
    We abbreviate $J = \agrid{4p\ell}$ and denote the apex vertex of $J$ by $u$.
    Consider the corresponding minor model $\pi$ of $J$
    in which $\tw(J - \piback(X))\le \ell$.

    Case I: $u \in \piback(X)$.   
    Divide $J - u = \grid{4p\ell}$ into $p^2$ subgrids of side $4\ell$.
    Suppose that some subgrid does not intersect $\piback(X)$.
    Then  $J - \piback(X)$ contains $\grid{4\ell}$ 
    as a subgraph.
    This is impossible due to \Cref{lem:prelim:grid}.
    Consequently, each of the $p^2$ subgrids intersects $\piback(X)$.
    By contracting each subgrid into a single vertex, we obtain an $X$-rooted minor model of $\agrid{p}$ in $G$.
    Then \Cref{lem:prelim:rooted-torso} implies that $\agrid{p}$ is a minor of $\torso(G,X)$,  contradicting the assumption.

    Case II: $u \not\in \piback(X)$.
    Since $X$ is $p$-adhesive in $G$, \Cref{lem:prelim:adhesive-remains} implies that $\piback(X)$ is $p$-adhesive in $J$ and so $|N_J(u) \cap \piback(X)| \le p$.
    Let $C$ denote the connected component of $J - \piback(X)$ containing $u$.
    It follows that $C$ contains $\grid{4p\ell}$ with at most $p$ vertices removed.
    \Cref{lem:prelim:grid} implies that $\tw(C) \ge 4p\ell - p$.
    On the other hand we have $\tw(C) \le \ell$.
    Together this gives $4p\ell \le p + \ell$ which is impossible as $4p\ell \ge 2p + 2\ell > p + \ell$.
    This contradiction concludes the proof.

\end{proof}

\subsection{Central apices}

We will measure the progress of our algorithm by counting the number of remaining apices in the centroid bag of a structural decomposition.

\begin{definition}
A graph $G$ belongs to the class \coldef{$\prop(p,k)$} if there exist sets $A \sub X \sub V(G)$ such that:
    \begin{enumerate}
        \item $X$ is a $\frac 1 2$-balanced separator in $G$,
        \item $X$ is $p$-adhesive in $G$,
        \item $\torso(G,X) - A$ is $\agrid{p}$-free,
        \item $|A| \le k$.
    \end{enumerate}
When $p,k$ are clear from the context, we refer to $(X,A)$ as a \coldef{central pair} of $G$.
\end{definition}

A central pair does not need to be unique but
 in our arguments it will suffice to fix any such pair.
 First, we show that every proper minor-closed graph class is contained in some class $\prop(p,k)$.

\begin{lemma}\label{lem:lean:minor-to-central}
    There is a polynomial function \fref{lem:lean:minor-to-central} such that 
    every $K_h$-free graph $G$ belongs to the class $\prop(\fref{lem:lean:minor-to-central}(h),\fref{lem:lean:minor-to-central}(h))$.
\end{lemma}
\begin{proof}
    Let $(T,\chi)$ be the tree decomposition of $G$ given by \Cref{thm:prelim:gmst}
    and let $s = \fref{thm:prelim:gmst}(h)$.
    For every $t \in V(T)$ the graph $\torso(G,\chi(t))$ is $s$-near-embeddable and $\chi(t)$ is $s$-adhesive in $G$.
    By \Cref{lem:prelim:central-bag} there is $t \in V(T)$ for which $X:=\chi(t)$ is a \balsep 1 2 in $G$.
    Let $A \sub X$ be the set of $\le s$ apices of $\torso(G,X)$.
    By \Cref{lem:prelim:almost-embed-apex-free} the graph $\torso(G,X)-A$ is $\agrid{\fref{lem:prelim:almost-embed-apex-free}(s)}$-free.
    Hence $(X,A)$ is a central pair for $G$ with $p=\fref{lem:prelim:almost-embed-apex-free}(s)$ and $k=s$.
    We can assume that $\fref{lem:prelim:almost-embed-apex-free}(s) \ge s$.
    Thus the lemma holds for $\fref{lem:lean:minor-to-central}(h) = \fref{lem:prelim:almost-embed-apex-free}(\fref{thm:prelim:gmst}(h))$.
\end{proof}

The class $\prop(p,k)$ is not hereditary because removing some vertices may invalidate $X$ as a balanced separator and move the ``center of mass'' elsewhere.
However, we will show that this scenario must create a small balanced separator in the considered subgraph, resulting in a win-win argument.

\begin{lemma}[Central pair in a subgraph]
\label{lean:decrease}
    Suppose that $G \in \prop(p,k)$ and let $(X,A)$ be the corresponding central pair.
    Suppose that $U \sub V(G)$ is connected in $G$ and $|U| > \frac 3 4 |V(G)|$. 
    Then either $G[U]$ has a $\frac 2 3$-balanced separator of size
    $\le p$ or $G[U] \in \prop(p,|A \cap U|)$.
\end{lemma}
\begin{proof}
    Let $X' = X \cap U$. Observe that $X'$ is $p$-adhesive in $G[U]$.
    Next, $\torso(G[U],X') - (A \cap U)$ is a subgraph of $\torso(G,X) - A$ so  $\torso(G[U],X')$ has a \agrid{p}-deletion set $A \cap U$. 
    If $X'$ is a  $\frac 1 2$-balanced separator in $G[U]$ then we already have $G[U] \in \prop(p,|A \cap U|)$.
    Suppose that this is not the case and let $C'$ be the unique connected component of $G[U] - X'$ larger than $|U|/2$.
    There is a unique connected component $C$ of $G - X$ that contains $C'$, hence $|N_{G[U]}(C')| \le |N_G(C)| \le p$.
    We claim that $S = N_{G[U]}(C')$ is a  $\frac 2 3$-balanced separator in $G[U]$.
    Each connected component $D$ of $G[U] - S$ is either a subgraph of $G[U] - C'$ or $D$ is contained in $C'$.
    In the first case $|D| \le |U|/2$.
    In the second case $|D| \le |C'| \le |C| \le |V(G)|/2$.
    Since  $|U| > \frac 3 4 |V(G)|$ we get that $|D| < \frac 2 3 |U|$.
    The lemma follows.
\end{proof}

In the next lemma we analyze the relation between the vertex set $X$ from a central pair and a centroid bag $Z$ from an unbreakable decomposition.
We show that either these two sets are closely aligned or the graph has a small balanced separator.

\begin{figure}[h]
    \centering
    \includegraphics[width=0.7\textwidth]{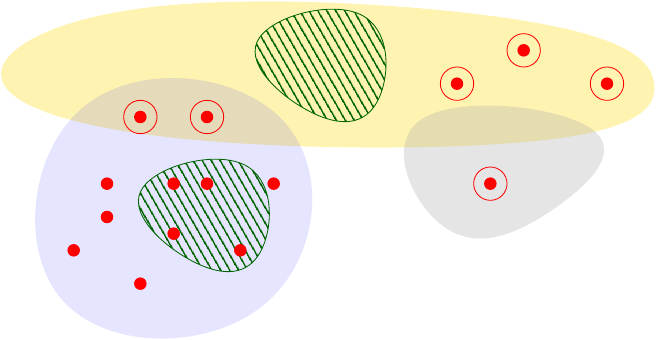}
    \caption{An illustration to the proof of \Cref{lean:lean-vs-clique}.
    The set $X$ is represented by the yellow oval area and two connected components of $G-X$ are sketched in purple and gray.
    We denote by $C$ the vertex set of the left component; the set $N_G(C) \sub X$ is the shaded area inside the oval.
    Next, the set $Z$ is represented by red disks.
    Suppose that $|Z \cap C| > p$.
    By the unbreakability of $Z$ we infer that $|Z \sm C| \le p$; these vertices are marked with circles.
    We show that then $S = N_G(C) \cup (Z \sm C)$ forms a \balsep 1 2.
    To prove this, we consider a connected set $D \sub V(G) \sm S$ (dashed area).
    If $D$ lies in the purple area, then its size is bounded by $|C|$.
    Otherwise $D$ is disjoint from $Z$ so it cannot be too large since $Z$ is \balsep 1 2.
    }
    \label{fig:twoseps}
\end{figure}

\begin{lemma}[Two large balanced separators]
\label{lean:lean-vs-clique}
    Let $p$ be a positive integer, $G$ be a graph, and $X,Z \sub V(G)$. Assume that:
    \begin{itemize}
        \item both $X,Z$ are $\frac 1 2$-balanced separators in $G$,
        \item $X$ is $p$-adhesive in $G$,
        \item $Z$ is $(p,p)$-unbreakable in $G$,
        \item $G$ admits no  $\frac 1 2$-balanced separator of size $\le 2p$.
    \end{itemize}
    Then each connected component of $G - X$ contains at most $p$ vertices from~$Z$. 
\end{lemma} 
\begin{proof}
    Let $C$ be the vertex set of a connected component of $G - X$.
    Since $X$ is $p$-adhesive, we have $|N_G(C)| \le p$.
    Consider the separation $(N_G[C], V(G) \sm C)$ of order $\le p$.
    Since $Z$ is $(p,p)$-unbreakable, one of the
     sets $Z \cap C$, $Z \sm C$ has at most $p$ elements.

    Suppose for the sake of contradiction that $|Z \cap C| > p$.
    This implies $|Z \sm C| \le p$.
    We claim that $S = N_G(C) \cup (Z \sm C)$ is a $\frac 1 2$-balanced separator (see \Cref{fig:twoseps}).
    Since $|S| \le 2p$, this would contradict the assumption that $G$ does not admit a balanced separator this small.

    Let $D$ be a connected vertex set in $G-S$: either $D \sub C$ or $D \cap C = \emptyset$.
    In the first case $|D| \le |C| \le \frac n 2$ because $X$ is a \balsep 1 2.
    In the second case $D$ is disjoint from $Z$.
    But $Z$ is a \balsep 1 2, which implies that $|D| \le \frac {|V(G)|} 2$.

    We have thus shown that $S$ is indeed a \balsep 1 2, which by contradiction implies that $|Z \cap C| \le p$.  
\end{proof}

We use the previous lemma to analyze the structure of $Z$-edge-rooted minors 
when $Z$ is a centroid bag from an unbreakable decomposition of $G \in \prop(p,k)$.
Specifically, we show that the image of the apex set $A$ from the central pair in $G$ forms an apex set in the considered minor, albeit with respect to a slightly larger excluded apex grid.

\begin{lemma}[Edge-rooted minor $\to$ apex-minor-free]
\label{lem:lean:edge-rooted}
    Let $p \ge 1, k \ge 0$. Suppose that $G \in \prop(p,k)$ and let $(X,A)$ be the corresponding central pair. Next, let $Z \sub V(G)$ and $H$ be a graph.
    Assume that:
    \begin{itemize}
        \item $Z$ is a $p$-adhesive $(p,p)$-unbreakable $\frac 1 2$-balanced separator in $G$,
        \item $H$ is a $(Z\sm A)$-edge-rooted minor of $G-A$,
        \item $G$ has no $\frac 1 2$-balanced separator of size $\le 2p$.
    \end{itemize}
    Then $H$ is $\agrid{4p^2}$-free. 
\end{lemma}
\begin{proof}
    From \Cref{lean:lean-vs-clique} we know that each connected component of $G-X$ contains at most $p$ vertices from $Z$.
    Let $\pi \colon V(H) \to 2^{V(G)\sm A}$ be the corresponding minor model of $H$.
    Next, let $M_X = \piback(X\sm A)$ and $M_Z = \piback(Z\sm A)$.
    Recall that $M_Z$ forms a vertex cover for $H$.
    Consider a connected set $C \sub V(H)$ that is disjoint from $M_X$.
    The set $C \cap M_Z$ forms a vertex cover in $H[C]$.
    The union of $\pi(C)$ must be contained in a single connected component of $G-X$, hence $|C \cap M_Z| \le p$.
    We have thus shown that every connected component of $H-M_X$ has a vertex cover of size $\le p$ which implies that $\tw(H-M_X) \le p$.
    In other words, $H$ is a $(X\sm A,p)$-tw-rooted minor of $G-A$.
    As $\torso(G-A,\,X\sm A)$ is $\agrid{p}$-free and $(X\sm A)$ is $p$-adhesive, we can take advantage of \Cref{lean:vc-rooted-free} with $\ell = p$.
\end{proof}

\subsection{Truncated quotient graphs}

Now we analyze the two-step contraction process discussed in \Cref{sec:overview:general}.
The partition $\pcal$ below will correspond to the heavy-light partition of a spanning tree.
The following definition is illustrated on \Cref{fig:truncate}.

\begin{definition}
    Let $G$ be a graph, $\pcal$ be a partition of $V(G)$ into connected parts, and $Z \sub V(G)$.
    The \coldef{truncated quotient graph} of $(G,\pcal,Z)$ is a node-weighted graph $Q$ obtained by first contracting each part $P \in \pcal$ into a single vertex and then contracting every edge that has been connecting parts of $\pcal$ that are disjoint from $Z$.
    The weight of $v \in V(Q)$ is equal to the number of vertices of $G$ contracted into $v$.
\end{definition} 

\begin{figure}[h]
    \centering
    \includegraphics[width=0.8\textwidth]{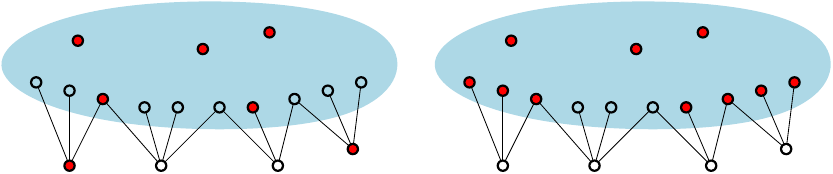}
    \caption{The blue area represents the vertex set $\piback(Z)$ in the graph $Q$.
    It forms a vertex cover for $Q$.
    The two figures show how a set $S \sub V(Q)$ (red vertices on the left) is transformed into $\widehat{S}$ (red vertices on the right).
    }
    \label{fig:truncated-lem}
\end{figure}

We make note of several properties of the graph $Q$. 
At the same time, we show how to adjust a separator in $Q$ to only use vertices that correspond to single parts of $\pcal$. 
The relation between sets $S, \widehat{S}$ in the next lemma is depicted on
 \Cref{fig:truncated-lem}.

\begin{lemma}
\label{lem:lean:truncated}
    Let $Q$ be the truncated quotient graph of $(G,\pcal,Z)$, $\pi \colon V(Q) \to 2^{V(G)}$ be the corresponding contraction model, and $S \sub V(Q)$. 
    Define the set $\widehat{S} \sub V(Q)$ as follows.
    \[\widehat{S} = (S \cap \piback(Z)) \cup \bigcup_{v \in S \sm \piback(Z)} N_Q(v)\]
Then the following properties hold.
    \begin{enumerate}
        \item $Q$ is a $Z$-edge-rooted minor of $G$.
        \label{item:truncated:edge-rooted}
        \item If $Z$ is $p$-adhesive in $G$, then $|\widehat{S}| \le p\cdot |S|$.
        \label{item:truncated:adhesive}
        \item If $Z$ is a $\frac 1 2$-balanced separator in $G$ and $S$ is a $\frac 1 2$-balanced separator in $Q$, then  $\pi(\widehat{S})$ is a $\frac 1 2$-balanced separator in $G$.
        \label{item:truncated:balanced}
        \item If $Z$ is a $\frac 1 2$-balanced separator in $G$ and
        $C$ is a connected component of $G - \pi(\widehat{S})$ larger than $|V(G)|/2$ then $C$ is contained in some connected component of $G - \pi(S)$.
        \label{item:truncated:big-cc}
        \item For every $v \in \widehat{S}$ the set $\pi(v)$ is a part of the partition $\pcal$.
        \label{item:truncated:image}
    \end{enumerate}
\end{lemma}
\begin{proof}
    \Cref{item:truncated:edge-rooted}: Consider $uv \in E(Q)$.
    Suppose that $u \not\in  \piback(Z)$.
    Since the edge $uv$ has not been contracted, it must be $v \in \piback(Z)$.

    \Cref{item:truncated:adhesive}: If the set $Z$  is $p$-adhesive in $G$ then by \Cref{lem:prelim:adhesive-remains} the set $\piback(Z)$ is $p$-adhesive in $Q$.
    By  \Cref{item:truncated:edge-rooted}, when $v \in S \sm \piback(Z)$ then $N_Q(v) \sub \piback(Z)$ hence $|N_Q(v)| \le p$.
    Consequently, every such $v$ contributes $\le p$ vertices to $\widehat{S}$ while every $v \in S \cap \piback(Z)$ contributes only itself.

    \Cref{item:truncated:balanced}: Since the weight of each vertex $v \in V(Q)$ equals $|\pi(v)|$ and contraction preserves separation, we get that $\pi(S)$ is a \balsep 1 2 in $G$.
    The same naturally holds for $\pi(S) \cup \pi(\widehat{S})$.
    Let $C$ be a connected component of $G - \pi(\widehat{S})$ that is not a connected component of $G - (\pi(S) \cup \pi(\widehat{S}))$.
    Then $V(C) = \pi(v)$ for some $v \in V(Q) \sm \piback(Z)$ so
    $V(C) \cap Z = \emptyset$.
    Since $Z$ is a \balsep 1 2 in $G$, it follows that  $|V(C)| \le |V(G)|/2$.

    \Cref{item:truncated:big-cc}: By the same argument as above, it cannot be $V(C) = \pi(v)$ for any $v \in V(Q) \sm \piback(Z)$ since $|V(C)| > |V(G)|/2$.
    Hence $C$ is a connected component of $G - (\pi(S) \cup \pi(\widehat{S}))$ which implies that there is a component of $G - \pi(S)$ containing $C$.
    
   \Cref{item:truncated:image}: 
   If $\pi(v)$ is a union of more than one part then $\pi(v) \cap Z = \emptyset$.
   But $v \in \widehat{S}$ implies $v \in \piback(Z)$.
\end{proof}

\subsection{Main algorithm} 

We are ready to put all the pieces together.
We construct a truncated quotient graph $Q$ with respect to set $Z$ being a centroid bag in an unbreakable decomposition and via \Cref{lem:lean:edge-rooted} we show that the central apices of $G$ translate into apices of $Q$.
Then we either find a balanced separator in $Q$ or detect some apex using \Cref{lem:radius:apex-detection}.

\begin{theorem}[Balanced path separator or central apex detection]
\label{lem:lean:main}
    There is a polynomial function \fref{lem:lean:main} and an algorithm that, given integer $p$, an $n$-sized graph $G$ from the class $\prop(p,k)$ where $k \le p$, and a spanning tree $T$ in $G$, runs in time 
    \[2^{\Oh(p^4)}
    \cdot n\log^{22} n,\] and computes a family of at most
    \[\fref{lem:lean:main}(p)\cdot \log^6 n\] vertex-disjoint $T$-paths, with vertex union denoted by $P$, so that one of the following holds:
    \begin{enumerate}
        \item the set $P$ is a $\frac 3 4$-balanced separator in $G$, or
        \item the largest connected component of $G-P$ belongs to the class $\prop(p,k-1)$.
    \end{enumerate}
In particular, when $k=0$ then $P$ must satisfy the first condition.
\end{theorem}
\begin{proof}
We specify the algorithm below.
\begin{enumerate}
    \item Run the algorithm from \Cref{thm:prelim:balanced-sep} with separator-size bound $2p$ and $\eps = \frac 1 {12}$.
    (Note that $\frac 2 3 + \frac 1 {12} = \frac 3 4$.)
    If it succeeds, we obtain a $\frac 3 4$-balanced separator of size $\le 2p$ and we terminate the algorithm.
    \item Run the algorithm from \Cref{cor:prelim:lean-central} to find a set $Z \sub V(G)$ that is a $p$-adhesive $(p,p)$-unbreakable \balsep 1 2.
    \item Compute a partition $\pcal$ of $V(G)$ into vertex sets inducing $T$-paths using \Cref{lem:prelim:heavy-light}. It guarantees that $\diam(G/\pcal) \le 2\log n$.
    \item Construct the truncated quotient graph $Q$ of $(G,\pcal,Z)$; let $\pi$ denote its contraction model.
    Since contractions cannot increase diameter, we have
    $\diam(Q) \le 2\log n$.
    \item Run the algorithm from \Cref{lem:radius:apex-detection} on $Q$ with $q = 4p^2$ and $d = 2\log n$.
    Depending on the outcome, proceed as follows.
    
    \begin{enumerate}
        \item Suppose that we obtain a tree decomposition $\tcal$ of $Q$ of width $w \le \fref{lem:radius:apex-detection}(4p^2) \cdot (2\log n)^6$. 
        We set $S$ to be the bag of $\tcal$  that forms a \balsep 1 2 with respect to vertex weights in $Q$.
        It can be found in linear time (\Cref{lem:prelim:central-bag}).
        
        Let $\widehat{S}$ be constructed as specified in \Cref{lem:lean:truncated} when given $S$.
        By \Cref{lem:lean:truncated}(\ref{item:truncated:image}), the family\footnote{
            Recall that we write $\pi[S]$ for the set family $\{\pi(v):v\in S\}$ and $\pi(S)$ for their union $\bigcup_{v\in S}\pi(v)$.
        } $\pi[\widehat{S}] \sub 2^{V(G)}$
        comprises valid $T$-paths only,  and by \Cref{lem:lean:truncated}(\ref{item:truncated:balanced}), their union forms a \balsep 1 2 in $G$.
        Next, \Cref{lem:lean:truncated}(\ref{item:truncated:adhesive}) ensures that $|\widehat{S}| \le (w+1)p$, so $\pi[\widehat{S}]$ constitutes a valid output of the first kind.

        \item If we obtain the set $Y$ of size $\le 1+q^2d \in \Oh(p^4\log n)$ as the second possibility,
        let $\widehat{S}$ be constructed as specified in \Cref{lem:lean:truncated} for $S = Y$.
        By the same reasoning as above, we infer that the family $\pi[\widehat{S}] \sub 2^{V(G)}$ comprises separate $T$-paths only and $|\widehat{S}| \in \Oh(p^5\log n)$.
        Let $P$ be the vertex union of these paths, that is, $P = \pi(\widehat{S})$.
        \begin{enumerate}
            \item If $P$ is a \balsep 3 4 then  $\pi[\widehat{S}]$ is a valid output of the first kind.
            \item Otherwise, let $C$ be the unique connected component of $G-P$ larger than $\frac 3 4 |V(G)|$.
            Run the algorithm from \Cref{thm:prelim:balanced-sep} on $C$ with separator-size bound $p$ and $\eps = \frac 1 {12}$.
            If it succeeds in finding a \balsep 3 4 $M$ in $C$ of size $\le p$ return $\pi[\widehat{S}] \cup \{\{v\} \mid v \in M\}$.
            Now every connected component of $G - (P \cup M)$ has at most $\frac 3 4 |V(G)|$ vertices, so this is also a valid output of the first kind.
            \item If the algorithm from \Cref{thm:prelim:balanced-sep} in the previous step reported failure, output  $\pi[\widehat{S}]$.
        \end{enumerate}
    \end{enumerate}
\end{enumerate}

\paragraph{Correctness.}
From the description of the algorithm it is clear that we always output a family of $T$-paths (possibly singletons) of size $\poly(p)$ times at most $\log^6 n$.
It is also clear that we produce a valid output in all the cases except for the very last.
So it remains to prove that in this case $\pi[\widehat{S}]$ yields a valid output of the second kind.
As $G \in \prop(p,k)$ let us fix a central pair $(X,A)$ of $G$.
Recall that $q = 4p^2$.

\begin{claim}
    Suppose that the algorithm reached step (4).
    Then the vertex set $\piback(A) \sub V(Q)$ forms a $\agrid{q}$-deletion set in $Q$.
\end{claim}
\begin{innerproof}
    We need to show that $H = Q - \piback(A)$ is $\agrid{q}$-free.
    By \Cref{lem:lean:truncated}(\ref{item:truncated:edge-rooted}), $Q$ is a $Z$-edge-rooted minor of $G$.
    It follows that $H$ is a $(Z\sm A)$-edge-rooted minor of $G-A$.
    Because we have not terminated the algorithm in step (1), we know that $G$ admits no \balsep 1 2 of size $\le 2p$.
    Hence all the requirements of \Cref{lem:lean:edge-rooted} are satisfied with all the variables named exactly the same as here. 
    It follows that $H$ is $\agrid{q}$-free.
\end{innerproof}

Suppose now that the algorithm terminated in step (5.b.iii).
Since $\piback(A)$ is a $\agrid{q}$-deletion set in $Q$ of size $\le |A| \le p < q$, we know from
\Cref{lem:radius:apex-detection} that the returned set $Y$ must intersect $\piback(A)$. 
This means that $\pi(Y)$ intersects $A$.
Let $U \sub V(G)$ be the vertex set of the largest connected component of $G - P$ where $P = \pi(\widehat{S})$.
Since we have not finished in step (5.b.i) the size of $U$ is greater than $\frac 3 4 |V(G)|$.
By \Cref{lem:lean:truncated}(\ref{item:truncated:big-cc}) we know that 
there exists $U' \supseteq U$ that induces 
a connected component of $G - \pi(Y)$.
This implies that $U$ cannot contain all of $A$.
We now apply \Cref{lean:decrease}.
Since we have not finished in step (5.b.ii) we know that $G[U]$ admits no \balsep 2 3 of size $\le p$, so the first outcome of \Cref{lean:decrease} is ruled out.
It follows that $G[U] \in \prop(p,|A \cap U|)$ where $|A\cap U| < |A| \le k$, concluding the proof.

Finally, observe that when $k=0$ then $A = \emptyset$ and so \Cref{lem:radius:apex-detection} must output a tree decomposition, hence the algorithm terminates in step (5.a) with an output of the first kind.

\paragraph{Running time.} 
Executing the algorithm from \Cref{thm:prelim:balanced-sep} in steps (1) and (5.b.ii) takes time $2^{\Oh(p \log p)}n$.
The application of \Cref{cor:prelim:lean-central} in step (2) takes time $2^{\Oh(p^2 \log p)}n$.
The bottleneck comes from using \Cref{lem:radius:apex-detection} in step (5) with $q = 4p^2$ and $d = 2\log n$.
This gives time 
\[2^{O(q^2)}\cdot n \br{d^{21}\log n + d^8 \log^3 n} \in 2^{O(p^4)}\cdot n \log^{22} n.\]
\end{proof}

The dependence on $p$ can be improved by keeping track of two parameters in the running time analysis in \Cref{lem:radius:apex-detection}: $q$ and $k$.
Here, the first one is set to $\Oh(p^2)$ but the second one is bounded by $p$.
We decided not to optimize such dependencies in order to simplify the interface between different parts of the proof.

\subsection{Decomposition theorem}

For a graph $G$ a {\em spanning-tree function} $\fcal_G$ is a function that takes as an argument a connected vertex set $U \sub V(G)$ and returns some spanning tree of $G[U]$.

\begin{theorem}[Decomposition template]
\label{thm:template-decomp}
    Let $G$ be a $K_h$-free $n$-vertex connected graph and $\fcal_G$ be a spanning-tree function.
    Assume that we have access to an algorithm that, given subgraph $G[U]$ for connected $U \sub V(G)$, outputs $\fcal_G(U)$ in time $F(|U|)$ and the function $F$ is superadditive.
    Then one can, in time
    \[ 2^{\poly(h)} \cdot n\log^{23} n + \poly(h)\cdot F(n)\log n\]
    compute a hierarchical decomposition $(T,U,S)$ of $G$ 
    and a collection $(\pcal_t)_{t \in V(T)}$
    with the following properties for each $t \in V(T)$:

    \begin{enumerate}
        \item $\pcal_t$ is a family of vertex-disjoint $\fcal_G(U_t)$-paths,
        \item $|\pcal_t| \le \poly(h)\cdot \log^6 n$,
        \item $S_t = \bigcup_{P\in\pcal_t} V(P)$,
        \item the depth of the decomposition  is $\poly(h)\cdot \log n$.
    \end{enumerate}
\end{theorem}
\begin{proof}
    Let $U$ be a current vertex set to be separated; initially $U = V(G)$.
    We compute a tree $R = \fcal_G(U)$ using the provided algorithm. \micr{consider changing $T$ in $(T,U,S)$ or in the main algorithm}
    Then we run the algorithm from \Cref{lem:lean:main} with $p = \fref{lem:lean:minor-to-central}(h)$ on graph $G[U]$ and tree $R$.
    By \Cref{lem:lean:minor-to-central} the graph $G[U]$ belongs to $\prop(p,p)$ so the assumptions of \Cref{lem:lean:main} are satisfied.
    We receive a family $\pcal$ of $\fref{lem:lean:main}(p) \cdot \log^6 n$ disjoint $R$-paths.
    We create a node $t$ with $U_t = U$, $\pcal_t = \pcal$, and
     $S_t = \bigcup_{P\in\pcal_t} V(P)$.
     Then we
     recurse on each connected component of $G[U_t]-S_t$.

    We estimate the depth of this decomposition.
    Let $U_0 \supset U_1 \supset \dots \supset U_m$ be a sequence of vertex sets forming an ancestor-descendant chain.
    We claim that if $m > p$ then $|U_m| \le \frac 3 4 |U_0|$.
    Suppose not.
    Then for each $i \in [0,m-1]$ the algorithm from \Cref{lem:lean:main} must have finished with the second outcome.
    Since $G[U_0]$ is $K_h$-free it holds that $G[U_0] \in \prop(p,p)$.
    The specification of \Cref{lem:lean:main} implies that for each $i \in [m]$ the graph $G[U_i]$ belongs to $\prop(p,p-i)$.
    Hence $G[U_p] \in \prop(p,0)$.
    In this case \Cref{lem:lean:main} terminates with the first outcome and outputs a \balsep 3 4 implying that $|U_{p+1}| \le \frac 3 4 |U_p| \le \frac 3 4 |U_0|$.

    It follows that every ancestor-descendant chain in the decomposition has length at most $p\log_{4/3}n$ which bounds the depth of the decomposition.
    To estimate the running time, we consider all the invocations of \Cref{lem:lean:main} and spanning tree computations over all subgraphs $G[U_t]$, $t \in V(T)$.
    Since the vertex sets $U_t$ at each recursion level are disjoint and the function $F$ is superadditive, the total running time per level is 
    \( 2^{\Oh(p^4)} \cdot n\log^{22} n +  F(n),\) which bounds the total running time.
\end{proof}

\section{Applications}
\label{sec:app}

\subsection{Shortest path decomposition}

As the first application of the general decomposition construction, we prove \Cref{thm:intro:spd}.
To obtain an object consistent with \Cref{def:spd}, we stretch the decomposition tree to keep only one path at each node while increasing the depth to $\poly(h)\cdot\log ^7 n$.

\thmSpd*
\begin{proof}
Since $K_h$-free graphs are sparse (\Cref{lem:prelim:sparse}) we can assume that $n$ also bounds the number of edges in $G$.

    We instantiate \Cref{thm:template-decomp} for function $\fcal_G$ that, given $U \sub V(G)$, returns some shortest path tree in $G[U]$.
    We obtain a hierarchical decomposition $(T,U,S)$ and, for each $t \in V(T)$, a family $\pcal_t$ of $\poly(h)\cdot \log^6 n$ vertex-disjoint shortest paths in $G[U_t]$.
    Recall that $S_t$ denotes the union of their vertices.
    We split each node $t$ into $|\pcal_t|$ nodes, each assigned to a single path.
    We choose any path $P' \in \pcal_t$, assign it to the current node,
    and recurse on the connected components $G[U_t] - V(P')$.
    Since the paths are vertex-disjoint and each spans a connected subgraph of $G[U_t]$, every remaining path in $\pcal_t$ is fully contained in some component of $G[U_t] - V(P')$ so we can proceed recursively.
    Observe that the components that we reach with an empty family of paths are exactly the components of $G[U_t] - S_t$.
    Therefore this modification preserves the properties of a hierarchical decomposition and magnifies its depth by the factor $\max_{t \in V(T)} |\pcal_t| \le \poly(h)\cdot \log^6 n$.
\end{proof}

\subsection{Approximate distance oracle}

As the definitions and related previous work have been already covered in \Cref{sec:intro:app}, we move directly to the construction.
Once an SPD is computed, an approximate distance oracle can be constructed using 
 now-standard ideas from \cite{thorup2004compact, thorup07, kawarabayashi2011linear}.
We provide a full proof for completeness.

First, we formalize the concept of ``portals'', mentioned in \Cref{sec:intro:app}.

\begin{definition}[$\eps$-covering set]
\label{def:oracle:anchor}
    Let $H$ be an undirected weighted graph, $u \in V(H)$, and $Q$ be a shortest path in~$H$ with a fixed endpoint $q^*$.
    A set $A$ of triples $(q_i,d^*_i,\ell_i) \in V(Q) \times \rr \times \rr$ is {\em $\eps$-covering} for $(Q,u)$ if the following conditions hold:
    \begin{enumerate}
        \item for every $(q_i,d^*_i,\ell_i) \in A$ we have $d_H(u,q_i) \le d^*_i$, 
        \item for every $(q_i,d^*_i,\ell_i) \in A$ we have $\ell_i = d_H(q^*,q_i)$, and 
        \item for every $w\in V(Q)$ we have 
    \[d_H(u,w) \le \min_{(q_i,d^*_i,\ell_i) \in A} \br{d^*_i + d_H(q_i,w)} \le \br{1+\eps}\cdot d_H(u,w).\]
    \end{enumerate}
\end{definition}

A construction of $\eps$-covering sets 
has first appeared in \cite{thorup2004compact, thorup07}.
We summon a statement with explicit bounds from \cite{vanderlaan26}.
The standard definition of an $\eps$-covering set does not include the last coordinate $\ell_i$ (distance from the endpoint of $Q$) but we include it to simplify the interface between the lemmas.
These distances can be easily computed for all vertices on $Q$ in linear time. 

\begin{lemma}[{\cite[Lemma 10]{thorup07}} {\cite[Lemma 7]{vanderlaan26-arxiv}}]
\label{lem:oracle:anchor}
Let $H$  be an undirected weighted graph, let $Q$ be a
shortest path in $H$, and let $\eps \in (0,1)$ be a parameter. 
For each vertex $u \in  V(H)$ one can compute an $\eps$-covering set for $(Q,u)$ of size $\Oh(1/\eps)$ in total time
$\Oh(\eps^{-1}\cdot (n\log^2 n + m \log n))$ where $n = |V(H)|$, $m=|E(H)|$.
\end{lemma}

The algorithm in \Cref{lem:oracle:anchor} computes single
source shortest paths on several induced subgraphs of $H$.   
Since we work with minor-free graphs, one could shave off one $\log n$ factor by plugging in a linear-time algorithm for single
source shortest paths, as done in \cite{thorup2004compact} in the planar case.
We do not pursue this refinement though because we will accumulate more $\log n$ factors later. 

The next lemma lets us combine two $\eps$-covering sets without testing all pairs and quickly answer a query once an intersected separator path is fixed.
We assume that one endpoint $q^*$ of the path $Q$ is fixed (in \Cref{def:oracle:anchor}) when we compute of $\eps$-covering sets with respect to $Q$.

\begin{lemma}[Local query]
\label{lem:oracle:query}
Let $H$  be an undirected weighted graph, let $Q$ be a
shortest path in $H$,  and let $\eps \in (0,1)$ be a parameter. 
Suppose that one is given $u,v \in V(H)$ together with $\eps$-covering sets $A_u,A_v$ for $(Q,u), (Q,v)$, each sorted w.r.t. the last coordinate.

Then in time $\Oh(|A_u| + |A_v|)$ one can output a number $\delta$ such that 
$d_H(u,v) \le \delta \le \br{1+\eps}\cdot d^Q_H(u,v)$
where $d^Q_H(u,v)$ denotes the length of the shortest $(u,v)$-walk in $H$ that intersects $V(Q)$.
\end{lemma}
\begin{proof}
    We first give a quadratic algorithm, analyze its correctness, and then improve the running time to linear. The first algorithm is simple:
    for each $(q_i,d^*_i,\ell_i) \in A_u$ and $(q_j,d^*_j,\ell_j) \in A_v$ we compute $\delta(i,j) := d^*_i + |\ell_i - \ell_j| + d^*_j$ and return the minimum $\delta$ of these numbers.

    We argue that $\delta$ is a correct output.
    Recall that $d^*_i$ upper bounds the distance from $q_i$ to the source vertex ($u$ or $v$).
    Let $q^*$ be the fixed endpoint of $Q$ from \Cref{def:oracle:anchor}.
    Since $q_i,q_j$ lie on the shortest path $Q$ we have $ |\ell_i - \ell_j| = |d_H(q^*,q_i) - d_H(q^*,q_j)| = d_H(q_i,q_j)$ so $\delta(i,j) \ge d_H(u,v)$ by triangle inequality.
    This implies that $\delta \ge d_H(u,v)$.

    Now we focus on the upper bound for $\delta$.
    Let $P$ be the shortest $(u,v)$-walk in $H$ that intersects $V(Q)$ and let $w \in V(P) \cap V(Q)$.
    \Cref{def:oracle:anchor} guarantees that there exist  $(q_i,d^*_i,\ell_i) \in A_u$, $(q_j,d^*_j,\ell_j) \in A_v$ such that $d^*_i + d_H(q_i,w) \le \br{1+\eps} \cdot d_H(u,w)$ and $d^*_j + d_H(q_j,w) \le \br{1+\eps} \cdot d_H(v,w)$.
    We have $d_H(q_i,q_j) \le d_H(q_i,w) + d_H(w,q_j)$.
    Hence
    \begin{align*}
    \delta(i,j) = &\,\, d^*_i + d_H(q_i,q_j) + d^*_j  \\ \le &\br{d^*_i + d_H(q_i,w)} + \br{d^*_j + d_H(q_j,w)}  \\ \le &\br{1+\eps}\cdot\br{ d_H(u,w) +  d_H(w,v)} = \br{1+\eps}\cdot d^Q_H(u,v).
     \end{align*}

     Finally, we improve the running time to $\Oh(|A_u| + |A_v|)$.
     We scan $(q_i,d^*_i,\ell_i) \in A_u$ in the order of increasing $\ell_i$ and for each $i$ we want to quickly detect $(q_j,d^*_j,\ell_j) \in A_v$ with $\ell_j \le \ell_i$ that minimizes $\delta(i,j)$.
     The assumption $\ell_j \le \ell_i$ simplifies the formula for  $\delta(i,j)$ to $d^*_i + \ell_i - \ell_j + d^*_j$.
     Hence these two terms are independent and it suffices to keep track of the minimum value of $d^*_j - \ell_j$ during the scan.
     In the same way, we can scan the lists in the opposite direction to find minimum $\delta(i,j)$ over pairs with $\ell_j > \ell_i$.

\end{proof}


The two lemmas above enable us to
turn an SPD into a
$(1+\eps)$-approximate distance oracle.

\begin{lemma}
\label{lem:oracle:spd-oracle}
    There is an algorithm that, given an $n$-vertex $m$-edge weighted graph $G$,  its shortest path decomposition $(T,U,S,P)$ of depth $d$, and parameter $\eps \in (0,1)$, runs in time $\Oh(d\cdot\eps^{-1} \cdot (n\log^2 n + m\log n))$ and constructs a $(1+\eps)$-approximate distance oracle in space $\Oh(d\cdot\eps^{-1} \cdot n)$ with query time $\Oh(d\cdot\eps^{-1})$.

\end{lemma}
\begin{proof}
    For each $t \in V(T)$ we apply \Cref{lem:oracle:anchor} to the graph $G[U_t]$ and its shortest path $P_t$ to compute the $\eps$-covering sets for all $u \in U_t$.
    We sort each computed $\eps$-covering set w.r.t. the last coordinate.
    This provides the information needed in \Cref{lem:oracle:query}.
    Since the sets $U_t$ are disjoint at each level of $T$, processing each level takes total time $\Oh(1/\eps \cdot (n\log^2 n + m\log n))$ and produces $\Oh(n/\eps)$ data to be stored.
    
    For each $u \in V(G)$ we record $t_u$ as the unique node $t \in V(T)$ for which $u \in S_t$.

    Consider a query $(u,v)$.
    Let $t_{uv}$ be the lowest common ancestor of $t_u,t_v$; it can be easily located in time $\Oh(d)$.
    We consider all the ancestors of $t_{uv}$ (inclusively). For each such $t$ we apply \Cref{lem:oracle:query} to graph $H = G[U_t]$ and its shortest path $P_t$.
    In time $\Oh(1/\eps)$ we receive a number $\delta_t$ such that $d_G(u,v) \le d_H(u,v) \le \delta_t \le (1+\eps)\cdot d_H^{P_t}(u,v)$.
    We return the minimum $\delta$ of $\delta_t$ over all considered $t$.

    We claim that $\delta\le (1+\eps) \cdot d_G(u,v)$.
    Let $Q$ be the shortest $(u,v)$-path in $G$.
    Observe that $V(Q)$ must intersect $V(P_{t})$ for some ancestor of $t_{uv}$ because the union of these vertex sets forms a $(u,v)$-separator in $G$.
    Let $t_Q$ be the lowest ancestor of $t_{uv}$ for which $V(Q) \sub U_{t_Q}$ and $P = P_{t_Q}$.
    Then  $V(Q) \cap  V(P) \ne \emptyset$ and so $d_G(u,v) = d_H^{P}(u,v)$ for $H = G[U_{t_Q}]$.
    It follows from \Cref{lem:oracle:query} that $\delta \le \br{1+\eps}\cdot d_G(u,v)$.   
\end{proof}

Supplying the decomposition from \Cref{thm:intro:spd} to \Cref{lem:oracle:spd-oracle} gives the theorem described in \Cref{sec:intro:app}.

\begin{theorem}
\label{thm:oracle:main}
    There is an algorithm that, given an $n$-vertex $K_h$-free weighted graph $G$ and parameter $\eps \in (0,1)$, runs in time 
    \[ 2^{\poly(h)} \cdot n\log^{23} n + \poly(h)\cdot\eps^{-1} \cdot n\log^9 n\] 
    and constructs a $(1+\eps)$-approximate distance oracle for $G$ in space $\poly(h)\cdot\eps^{-1} \cdot n\log^7 n$ with query time  $\poly(h)\cdot\eps^{-1} \cdot \log^7 n$.
\end{theorem}

\subsection{Reachability oracle}
\label{sec:app:reach-oracle}

\paragraph{Background.}
We move on to applications in digraphs, i.e., directed graphs.
For a digraph $G$, a \coldef{reachability oracle}  is 
a data structure that, when queried for vertices $u,v \in V(G)$, reports if $v$ is reachable from $u$ in $G$.
In general digraphs, there exists a conditional lower bound based on the {\em Triangle Conjecture} indicating that we should
not expect a reachability oracle with both almost-linear preprocessing time and subpolynomial query time~\cite{alman2020dynamic}.

Together with the approximate distance oracle, Thorup~\cite{thorup2004compact} presented a
reachability oracle for planar digraphs with preprocessing time $\Oh(n\log n)$, space $\Oh(n\log n)$, and constant-time queries.
The space complexity was later improved to linear~ \cite{Hol15}.

The construction in~\cite{thorup2004compact} follows the same blueprint as for distance oracles but this time, instead of using shortest path separators, one needs to choose the separating paths from specially tailored spanning trees.
Again, when removing such a path from a graph, we only need to remember $\Oh(1)$ ``portals'' per vertex in order to fully encode the reachability relation.

It was hinted at the end of \cite{Abraham06-full} that path separators could be used to construct reachability oracles in general minor-free digraphs but we are not aware of any published proof of this claim.
The current-best construction gives subquadratic preprocessing and constant query~ \cite{Karczmarz25}.

\newcommand{\funcol}{Sienna4} 
\newcommand{\first}{{\color{\funcol}{\mathrm{first}}}}
\newcommand{\rel}{{\color{\funcol}{\mathrm{rel}}}}
\newcommand{\last}{{\color{\funcol}{\mathrm{last}}}}
\newcommand{\layer}{{\color{\funcol}{\mathrm{layer}}}}

\paragraph{Our construction.}
We extend Thorup's oracle to minor-free digraphs while preserving near-linear preprocessing time and increasing the query time from $\Oh(1)$ to $\mathrm{polylog}\, n$.
To this end, we use the more general variant of our decomposition (\Cref{thm:template-decomp}) where the separator paths are being selected from adversarially chosen spanning trees.
We do not follow the original exposition from~\cite{thorup2004compact} which involves splitting a graph into overlapping pieces, each with a separate spanning tree.
Instead, we adapt the construction from~\cite{our} where all the operations are performed on a single spanning tree.
It is more convenient to apply this approach when working with a general hierarchical decomposition.


In the statement below, given a tree $T$ and $u,v \in V(T)$ we denote by $T[u \to v]$ the unique $(u,v)$-path in $T$, oriented from $u$ to $v$.

\begin{lemma}[{\cite[Lemma 17]{our}}]
\label{lem:directed:layers}
    Given a weakly connected $n$-vertex digraph $G$ we can in linear time compute a layering function $\layer \colon V(G) \to [n]$ and a rooted spanning tree $T$ of $G$ so that the following holds for any $u,v \in V(G)$.
    \begin{enumerate}
        \item When 
        $v$ is reachable from $u$ in $G$
        then $|\layer(u) - \layer(v)| \le 1$. \label{item:layers:diff}
        \item When $u$ is an ancestor of $v$ in $T$ then $\layer(u) \le \layer(v)$. \label{item:layers:monotone}
        \item When $u$ is an ancestor of $v$ in $T$
        and $\layer(u) = \layer(v)$ then either $T[u\to v]$ or $T[v \to u]$ forms a~directed path in~$G$. \label{item:layers:dipath}
    \end{enumerate}
\end{lemma}

For a $T$-path $P$ and layering function $\layer$ we define a directed path $P_i := P \cap G[\layer^{-1}(i)]$.
\Cref{lem:directed:layers} ensures that $P_i$ is indeed a directed path in $G$.

Let $Q$ be a directed path in a digraph $H$ and $v \in V(H)$, let $\first_H(Q,v)$ denote the first vertex on $Q$ that is reachable from $v$ in $H$.
Next, we define $\last_H(Q,v)$ as the last vertex on $Q$ from which $v$ is reachable in $H$.
If such a vertex on $Q$ does not exist, we set $\first_H(Q,v) = \bot$ or $\last_H(Q,v) = \bot$.
We drop the subscript when $H$ is clear from the context.

\begin{lemma}
\label{lem:directed:correctness}
    Let $G,\layer, T$ be as in \Cref{lem:directed:layers}, $P$ be some $T$-path, and $u,v \in V(G)$.
    Then there exists a directed walk in $G$ from $u$ to $v$ intersecting $V(P)$ if and only if $|\layer(u) - \layer(v)| \le 1$ and there is an index $i \in [n]$ for which $|i - \layer(u)| \le 1$, $|i - \layer(v)| \le 1$, and $\last_G(P_i,v)$ is reachable from $\first_G(P_i,u)$ on $P_i$.
\end{lemma}
\begin{proof}
    The implication $(\Leftarrow)$ is trivial so we focus on the other direction.
    Let $Q$ be the directed $(u,v)$-walk in question and let $w \in V(Q) \cap V(P)$.
    Set $i = \layer(w)$.
    \Cref{lem:directed:layers}(\ref{item:layers:diff}) implies that $|i - \layer(u)| \le 1$ and $|i - \layer(v)| \le 1$.
    By definition, $\last_G(P_i,v)$ is reachable from $w$ in $P_i$ and
    $w$ is reachable from $\first_G(P_i,u)$ in $P_i$.
    This proves the implication $(\Rightarrow)$.
\end{proof}

The following lemma is based on {\cite[Lemma 2.5]{thorup2004compact}}.
We summon a formulation from \cite{our} that works for all indices $i$ simultaneously.

\begin{lemma}[{\cite[Claims 21 and 22]{our}}]
\label{lem:directed:compute}
    Given a weakly connected $n$-vertex digraph $G$ together with function $\layer$ and tree $T$ from \Cref{lem:directed:layers}, and a fixed $T$-path $P$, we can in total linear time compute the
    values $\first_G(P_i,v)$, $\last(P_i,v)$ for each pair $(i,v) \in [n] \times V(G)$ satisfying $|i - \layer(v)| \le 1$.
\end{lemma}

In \cite[Lemma 20]{our} an emulator for a planar digraph is constructed by recursively selecting three separating $T$-paths from the spanning tree from \Cref{lem:directed:layers}.
We generalize this construction using the path-selecting algorithm from
\Cref{thm:template-decomp}.

\begin{theorem}
\label{thm:directed:main}
    There is an algorithm that, given an $n$-vertex $K_h$-free digraph $G$, runs in time 
    \[ 2^{\poly(h)} \cdot n\log^{23} n\] 
    and constructs a reachability oracle for $G$ in space $\poly(h) \cdot n\log^7 n$ with query time  $\poly(h) \cdot \log^7 n$.
\end{theorem}
\begin{proof}
Again, since $K_h$-free graphs are sparse (\Cref{lem:prelim:sparse}) we can assume that $n$ also bounds the number of edges in $G$.
    As we can treat each weakly connected component separately, assume that $G$ is weakly connected.
    
    We decompose $G$ recursively using \Cref{thm:template-decomp} where the algorithm computing a spanning-tree function $\fcal_G$ is provided by \Cref{lem:directed:layers}.
    Since the latter algorithm runs in linear time, the total running time fits into the specification above.

    We obtain a hierarchical decomposition $(T,U,S)$ of $G$ of depth $\poly(h)\cdot \log n$, and for each $t \in V(T)$ we additionally get:
    \begin{enumerate}
        \item a layering function $\layer_t \colon U_t \to [|U_t|]$,
        \item a rooted spanning tree $\fcal_G(U_t)$ of $G[U_t]$,
        \item a family $\pcal_t$ of vertex-disjoint $\fcal_G(U_t)$-paths of size $\poly(h)\cdot \log^6 n$ whose vertex union equals the separator $S_t$.
    \end{enumerate}

    For each $t \in V(T)$ and each path $P \in \pcal_t$, we apply \Cref{lem:directed:compute} to the graph $G[U_t]$, function $\layer_t$, tree $\fcal_G(U_t)$, and path $P$.
    Then each vertex $v \in U_t$ receives 6 pointers to $V(P)$: these are the vertices $\first_{G[U_t]}(P_i,v)$, $\last_{G[U_t]}(P_i,v)$ for each $i \in [\layer_t(v)-1,\, \layer_t(v)+1]$.
    For each $t \in V(T)$ and $v \in U_t$ there are $6\cdot |\pcal_t|$ such pointers to be stored.
    Since the depth of $T$ is $\poly(h)\cdot \log n$, for each vertex $v \in V(G)$ we store $\poly(h)\cdot \log^7 n$ pointers in total.
    Also, the total running time of this phase is $\poly(h)\cdot n\log^7 n$ because the subgraphs at each decomposition level are vertex-disjoint.
    This concludes the construction of the reachability oracle.

    We claim that, given $u,v \in V(G)$, we can decide in time $\poly(h)\cdot \log^7 n$ whether $v$ is reachable from $u$ in $G$.
    The argument is similar to the one in \Cref{lem:oracle:spd-oracle}.
    Let $t_u,t_v \in V(T)$ be the unique nodes in $T$ for which $u \in S_{t_u}$ and $v \in S_{t_v}$, respectively.
    We consider all $t \in V(T)$ which are common ancestors of $t_u,t_v$; there are $\poly(h)\cdot\log n$ choices for $t$.  
    For each such $t$ we first check if $|\layer_t(u) - \layer_t(v)| \le 1$. 
    If yes, consider all indices $i \in [|U_t|]$ (at most 3) for which $|i - \layer_t(u)| \le 1$ and $|i - \layer_t(v)| \le 1$ and all paths $P \in \pcal_t$.
    For each such pair $(i,P)$ we check if $\first_{G[U_t]}(P_i,u)$ precedes $\last_{G[U_t]}(P_i,v)$ on the directed path $P_i$ (inclusively).
    If any of these checks is positive, we report that $v$ is reachable from $u$.

    To advocate correctness, first observe that a positive report implies reachability due to \Cref{lem:directed:correctness}.
    In the other direction, assume that $v$ is reachable from $u$ and let $Q$ be the corresponding directed $(u,v)$-path in $G$.
    Let $t \in V(T)$ be the lowest node for which $V(Q) \sub U_t$.
    Then $V(Q) \cap S_t \ne \emptyset$ hence there exists $P \in \pcal_t$ which intersects $Q$.
    Now \Cref{lem:directed:correctness} implies that there is an index $i$ inside the described range for which testing the pair $(i,P)$ gives a positive outcome.

    The time needed to address a single query is upper bounded by the depth of $T$ times the maximum size of $\pcal_t$ times $\Oh(1)$, because there are at most 3 indices $i$ to be tested for each $t \in V(T)$ and $P \in \pcal_t$.
\end{proof}

\subsection{Reachability emulators}

\paragraph{Background.}
For a digraph $G$ and a terminal set $R \sub V(G)$, a \coldef{reachability emulator}  for $(G,R)$ is a digraph $H$ with $R \sub V(H)$ such that for every $u,v \in R$ there exists a directed $(u,v)$-path in $G$ if and only if there exists a directed $(u,v)$-path in $H$.
Another name appearing in the literature is {\em reachability preserver} but this term usually refers to a subgraph of $G$ that forms a reachability emulator~\cite{abboud2018reachability, kogan2022having, Bodwin25}.

It is known that for every $(G,R)$ there exists a minor of $G$ on $\Oh(|R|^3)$ vertices and edges that is a reachability emulator for $(G,R)$~\cite{goranci2020improved}. 
In planar digraphs it can be improved to  $\Ot(|R|^2)$ and this bound is tight if the emulator is required to be a minor of $G$~\cite{goranci2020improved}.
Interestingly, such a barrier does not occur in {\em distance approximating minors}~\cite{Chang25}.

When we do not require $H$ to be a minor of $G$, then one can adapt Thorup's construction of a planar reachability oracle to build a reachability emulator of size $\Ot(|R|)$ in near-linear time~\cite{thorup2004compact, our}.
This can be extended to polynomial-time construction in minor-free graph families under the assumption that the Abraham-Gavoille theorem works with any system of spanning trees \cite{Bhattacharyya12}.
A different approach, based on VC set systems, yields
emulator size subquadratic in $|R|$ and subquadratic construction time~\cite{our}.

\paragraph{Our construction.} 
We give a near-linear-time algorithm for constructing 
near-linear-size reachability emulators in general minor-free graphs.


\begin{theorem}
\label{thm:directed:emulator}
    There is an algorithm that, given an $n$-vertex $K_h$-free digraph $G$ and vertex set $R \sub V(G)$, runs in time 
    \[ 2^{\poly(h)} \cdot n\log^{23} n\] 
    and constructs a reachability emulator for $(G,R)$ of size $\poly(h) \cdot |R|\log^7 n$.
\end{theorem}
\begin{proof}
    The proof follows the same route as in \Cref{thm:directed:main}.

    We decompose $G$ recursively using \Cref{thm:template-decomp} where the algorithm computing a spanning-tree function $\fcal_G$ is provided by \Cref{lem:directed:layers}.
    We obtain a hierarchical decomposition $(T,U,S)$ of $G$ of depth $\poly(h)\cdot \log n$, and for each $t \in V(T)$ we additionally get:
    \begin{enumerate}
        \item a layering function $\layer_t \colon U_t \to [|U_t|]$,
        \item a rooted spanning tree $\fcal_G(U_t)$ of $G[U_t]$,
        \item a family $\pcal_t$ of vertex-disjoint $\fcal_G(U_t)$-paths of size $\poly(h)\cdot \log^6 n$ whose vertex union equals the separator $S_t$.
    \end{enumerate}

    For a fixed $t \in V(T)$ we will construct a graph $H_t$ forming a reachability emulator for $(G[U_t], R \cap U_t)$.
    The construction is recursive and assumes that we have  already processed children of $t$.
    We initiate $H_t$ as the union of graphs $H_{t'}$ over children $t'$ of $t$.
    By an inductive argument, we know that this already preserves all the connections that use paths disjoint from $S_t$.
    
    For each path $P \in \pcal_t$, we apply \Cref{lem:directed:compute} to the graph $G[U_t]$, function $\layer_t$, tree $\fcal_G(U_t)$, and path $P$.
    Then each vertex $v \in U_t \cap R$ receives 6 pointers to $V(P)$: these are the vertices $\first_{G[U_t]}(P_i,v)$, $\last_{G[U_t]}(P_i,v)$ for each $i \in [\layer_t(v)-1,\, \layer_t(v)+1]$.
    We mark these vertices on $P_i$.
    Let $M_t \sub U_t$ denote the set of all vertices marked for all paths $P \in \pcal_t$.
    Note that $|M_t| \le 6|\pcal_t|\cdot |R \cap U_t|$.

    For each $i \in [|U_t|]$ and  $P \in \pcal_t$, if the path $P_i$ has at least one marked vertex, we create in $H_t$ a directed path $W^P_i$ on vertex set $M_t \cap V(P_i)$ with edges following the directions of $P_i$.
    Next, for each $v \in U_t \cap R$ and each $i \in [\layer_t(v)-1,\, \layer_t(v)+1]$ we insert edges $(v, \first_{G[U_t]}(P_i,v))$ and $(\last_{G[U_t]}(P_i,v),v)$ as long as these variables are not $\bot$.
    This concludes the construction.

    We argue that $H_t$ is a reachability emulator for $(G[U_t], R \cap U_t)$.
    Every edge in $H_t$ mimics some directed path in $G[U_t]$ so we only need to show that whenever $u$ can reach $v$ in $G[U_t]$ then it can do so in $H_t$, for every $u,v \in R \cap U_t$.
    Let $Q$ be a directed $(u,v)$-path in $G[U_t]$.
    If $V(Q) \cap S_t = \emptyset$ then $Q$ is fully contained in some weakly connected component $C$ of $G[U_t] - S_t$ so this connection is preserved in the graph $H_{t'}$ that forms a reachability emulator with respect to $t'$ being the child of $t$ with $U_{t'} = V(C)$.
    If $V(Q) \cap S_t \ne \emptyset$ then $Q$ intersects some $P \in \pcal_t$.
    By \Cref{lem:directed:correctness} we know that $\first_{G[U_t]}(P_i,u)$ precedes $\last_{G[U_t]}(P_i,v)$ on the directed path $P_i$ (inclusively)
    for some  $i \in [\layer_t(v)-1,\, \layer_t(v)+1]$.
    Hence the same holds with respect to the directed path $W^P_i$.
    Then, by construction, $v$ is reachable from $u$ in $H_t$ due to the connection alongside $W^P_i$.

    We output $H_r$ for $r$ being the root of $T$.
    The argument above implies that $H_r$ is a reachability emulator for $(G, R)$.
    Finally, we check the size of $H_r$.
    For each $t \in V(T)$ the graph $H_t$ accumulates all the vertices and edges from the children of $t$ and receives $\Oh(|R \cap U_t| \cdot |\pcal_t|)$ new vertices and edges.
    Hence when $v \in R$ belongs to $U_t$ it contributes $\Oh(|\pcal_t|)$ to the total number of vertices and edges.
    There are at most $\poly(h)\cdot \log n$ such $t$ for each $v$
    and $|\pcal_t| \le \poly(h)\cdot \log^6 n$.
    This upper bounds the total contribution of each $v \in R$ by $\poly(h)\cdot \log^7 n$.    
\end{proof}

It would be desirable to replace the $\log n$ factors in the emulator size with $\log |R|$ factors.
This can be done by first computing a reachability preserving minor of size $\Oh(|R|^3)$~\cite{goranci2020improved} and then applying \Cref{thm:directed:emulator} to this graph. 
However, the construction in~\cite{goranci2020improved} guarantees only polynomial running time, so this way we lose the near-linear time advantage. 
As we will shortly see, the $\log n$ factors are not problematic in our further applications. 

\subsection{Dynamic reachability}

\paragraph{Background.}
We apply the previous construction in dynamic algorithms.
A \coldef{fully dynamic reachability data structure} maintains a digraph under edge insertions/deletions and answers reachability queries.
One can assume that the initial graph is edge-less and focus on optimizing the running time for processing a single update and a single query.
While some conditional lower bounds for general digraphs have been very recently challenged~\cite{alman2026trulysubquadratic3sumtruly}, the best query/update time in the general case remains super-linear~\cite{van2019dynamic}.

With the help of \coldef{$r$-divisions} and a special kind of reachability emulators, Subramanian~\cite{subramanian1993fully} designed a data structure that processes each operation in time $\Ot(n^{2/3})$ as long as the maintained digraph remains planar.
This can be improved to $\Ot(n^{1/2})$ when we assume a fixed plane embedding~\cite{Diks07}.
Recently, Karczmarz and Włodarczyk~\cite{our} achieved an exponent slightly below $\frac 2 3$ in the general planar case via VC set systems.
They also obtained update/query time $\Oh_h(n^{1-\Omega(1/h^2)})$ for $K_h$-minor-free digraphs.
Apart from this, there is a {\em decremental} dynamic reachability data structure for minor-free digraphs with subquadratic total update time and constant query time~\cite{Karczmarz18, Karczmarz25}.

\newcommand{\Op}{\Oh^p_{h}}

\paragraph{Our construction.} 
We utilize our reachability emulators to achieve update/query time $\Ot_h(n^{2/3})$ for $K_h$-minor-free digraphs, almost matching the current-best data structure for planar digraphs.
We combine  \Cref{thm:directed:emulator} with the standard $r$-division approach, which we briefly sketch below.
In the remainder of this section, we use notation $\Oh^p_{h}(\cdot)$ to suppress factors $\poly(h)$.

We follow the construction from \cite{our} that maintains an $r$-division of the current graph with $r = n^{2/3}$.
The graph is being divided into $\Op(n/r) = \Op(n^{1/3})$ pieces, each of size $\le r$ and with boundary of size $\Op(\sqrt r) = \Op(n^{1/3})$. 
The algorithm runs in phases of length $n^{1/3}$.
At the beginning of each phase, an 
 $r$-division is recomputed from scratch in time $\Op(n\log n)$.
This amortizes to $\Op(n^{2/3}\log n)$ and the amortized guarantee can be improved to be worst-case by a standard trick. 

 For each piece $P$ with boundary $\partial P$ we maintain a reachability emulator for $(P,\partial P)$.
 They are all initialized at the phase start. 
 When an edge is inserted, we turn it into a singleton piece, accumulating at most $n^{1/3}$ such pieces during a phase.
 Next, we add its endpoints to the boundaries of their pieces and update their reachability emulators.
 When an edge is deleted, we recompute the reachability emulator of the piece accommodating it.
 To address a reachability query, we temporarily add the two vertices in question to their pieces' boundaries, recompute their emulators, and run 
 graph search on the union of all emulators.
 This is summarized as follows.

\begin{lemma}[Implicit in {\cite[Theorem 42]{our}}]
    Assume that, given a $K_h$-free $n$-vertex digraph $G$ and vertex set $R \sub V(G)$ of size $r$, one can construct a reachability emulator for $(G,R)$ of size at most $S_h(n,r)$ within time $T_h(n,r)$.
    Then there exists a fully dynamic reachability data structure for $K_h$-free digraphs with worst-case update and query time $$\Op(n^{2/3}\log n) + \Oh^p_h(1)\cdot T_h(n^{2/3},\, \Op(n^{1/3})) + \Op(n^{1/3})\cdot S_h(n^{2/3},\, \Op(n^{1/3})).$$ 
\end{lemma}

By plugging in the functions $S_h,T_h$ from \Cref{thm:directed:emulator} we immediately obtain exponent $2/3$.
The term $2^{\poly(h)}$ comes from the function $T_h$.
The exponent 23 at $\log n$ could be reduced by adjusting the choice of the parameter $r$ but we omit this minor optimization.

\begin{theorem}
\label{thm:directed:dynamic}
    There exists a fully dynamic reachability data structure for $K_h$-free digraphs with worst-case update and query time $2^{\poly(h)}\cdot n^{2/3}\log^{23} n$.
\end{theorem}

We believe that, using other techniques from~\cite{our}, it is possible to improve the exponent at $n$ to $2/3 - \Omega_h(1)$ and to obtain better bounds in the offline setting.
However, we do not pursue these improvements to keep the focus of this work.

\section{Conclusion}
\label{sec:conclusion}

We have presented a near-linear-time algorithm to compute hierarchical decompositions of polylogarithmic depth based on spanning-tree-path separators in $K_h$-minor-free graphs.
In this work we have  covered only the most direct applications of this theorem. 
Due to the wide range of applications of the Abraham-Gavoille theorem, collected in \Cref{tab:applications}, we expect more consequences to follow.
In particular, we believe that our decomposition algorithm can find applications in diameter estimation, distance approximating minors, transitive-closure spanners, clustering, labeled routing schemes, metric spanners, and tree covers. 

We leave it as an open question whether the query time of our data structures for approximate distances and reachability can be improved from polylogarithmic to constant, matching the bounds for planar graphs.
Another question is whether the $(1+\eps)$-approximate oracle can be extended to minor-free digraphs with bounded metric stretch while keeping near-linear preprocessing time, as is the case for planar digraphs~\cite{thorup2004compact}.

There are two potential refinements of \Cref{thm:intro:spd} left for future work.
The first one is to improve the depth of an SPD from $\Oh_h(\log^7 n)$ to $\Oh_h(\log n)$.
For this, the number of paths in one balanced separator should be reduced to $\Oh_h(1)$ as in \cite{Abraham06}. 
The current approach based on heavy-light partitions and the local treewidth property seems inadequate for this.
In particular, it would be already interesting to get rid of heavy-light partitions in the setting of apex-minor-free graphs.

We remark that a partial improvement would be possible if a better approximation algorithm for treewidth is available on minor-free graphs.
Specifically, assume that there is an algorithm that, given a $K_h$-free graph of treewidth $k$, runs in time $n\cdot \poly(k,h,\log n)$ and outputs a tree decomposition of width $\poly(h)\cdot k$.
Then the factor $d^6$ in \Cref{lem:radius:apex-detection} could be replaced with $d^2$, improving the final decomposition depth to $\poly(h)\cdot \log^3 n$.

The second potential improvement is to replace the exponential dependence on $h$ in the running time with a polynomial one, similarly as in \cite{BonnetKLLM26}.
As discussed in \Cref{sec:overview:apex-free}, in apex-minor-free graphs it is possible to achieve a polynomial dependence on the size of the excluded apex grid.

There are currently three places that make the dependence on $h$ exponential in the general case.
The first one concerns finding balanced separators in \Cref{thm:prelim:balanced-sep}.
This step could be replaced with \cite[Lemma 3.1]{FominLSPW18} by increasing the separator size and loosening the balance guarantee.
Another costly procedure involves computing a lean decomposition (\Cref{thm:prelim:lean}).
To replace it, one would need an algorithm computing a $(\poly(k),k)$-unbreakable decomposition in time $\poly(k,\log n)\cdot n$.
A~fully-polynomial algorithm for this task has been given in~\cite{LokshtanovSS24}.
However, the main bottleneck comes from employing the secret-guessing protocol for $k$ secrets with $2^{\Oh(k)}\log n$ queries.
It is known that the number of queries in such a protocol cannot be improved below $2^{\Omega(k)}$ even when the protocol can be adaptive~\cite{Noga07}.

We treat the novel application of the secret-guessing protocol as the most innovative technical piece of this work.
Can it find more algorithmic applications, possibly in situations where standard color-coding arguments fall short?
In hindsight, this technique looks as if perfectly tailored for designing near-linear FPT algorithms, even though it was developed in a totally different context.

\appendix
\section{Appendix}
\label{sec:appendix}

\subsection{Finding a balanced separator}
\label{sec:appen:balanced}

We provide a proof that the summoned algorithm from \cite{feige2006finding} runs in linear time.
It is based on the concept of a {\em Steiner partition} that divides the graph into connected subgraphs of comparable size.
We use a variant of this construction from \cite{FominLSPW18} where an explicit running time bound is provided.

\begin{lemma}[{\cite[Claim 3.3]{FominLSPW18}}]
\label{lem:prelim:connected-big-sets}
Suppose we are given a number $\lambda \in \rr_+$ and a tree $T$ on $n$ vertices with a measure $\mu$ on $V(T)$, such that $\mu(u) < \lambda$ for each $u \in V(T)$. Then one can in time $\Oh(n)$ find a family $\fcal =\{(R_1, u_1), \dots, (R_p, u_p)\}$ (with $u_i$’s not necessarily distinct) such that the following holds (in
the following, we denote $\widehat{R}_i = R_i \sm \{u_i\}$):
\begin{enumerate}
    \item for each $i \in [p]$, we have that $u_i \in R_i \sub V(T)$, $T[R_i]$ is connected, and $\lambda \le \mu(\widehat{R}_i) < 4\lambda$,
    \item  $\mu(V(T) \sm \bigcup_{i=1}^p \widehat{R}_i) < 2\lambda$,
\item sets $\widehat{R}_i$ are pairwise disjoint for $i \in [p]$.
\end{enumerate}
\end{lemma}

\thmBalSep*
\begin{proof} 
    We solve a slightly more general problem where we are additionally given a set $S_0 \sub V(G)$ and we restrict our search to balanced separators that contain $S_0$.
    Initially we set $S_0 = \emptyset$.

    We solve the general problem as follows.
    Either $S_0$ is already a $(\frac 2 3 + \eps)$-balanced separator and we are done or there is a unique connected component of $G-S_0$ larger than $(\frac 2 3 + \eps) n$.
    Let $C$ denote the vertex set of this component.
    We can further assume that $S \sm S_0 \sub C$.
    We can also assume that $n > \frac{32k}{\eps^2}$ as otherwise we can brute-force all size-$k$ subsets of $C$ in the claimed running time.

    Set $\lambda = \lceil \frac {\eps |C|}{8k} \rceil$ and let $T$ be any spanning tree of $G[C]$.
    The assumption on $n$ implies $\lambda > 1$.
    This allows us to take advantage of \Cref{lem:prelim:connected-big-sets} with uniform measure $\mu \equiv 1$.
    Since $\mu(\widehat{R}_i)$ is always lower bounded by $\lambda$ and these sets are pairwise disjoint, we get $p = |\fcal| \le  \frac {8k}{\eps}$.
    Again, the assumption on $n$ implies that $p \le \frac {\eps n}4$.

    Suppose that a \balsep 2 3 $S \supseteq S_0$ of size $\le k$ exists.
    We consider two options: either some vertex $u_i$ belongs to $S$ or not.
    In the first case, we guess this index $i$ and recurse on the instance ($G,k,S_0 \cup \{u_i\})$.
    Note that $u_i \not\in S_0$ so we can use this option only when $|S_0| < k$ and so the recursion depth is $k$.
    There are $p \le \frac {8k}{\eps}$ choices for $i$ so there are $2^{\Oh(k \log (k/\eps))}$ leaves in the recursion tree.

    Now we consider the case that $u_i \not\in S$ for each $i \in [p]$.
    Since the sets $\widehat{R}_i$ are pairwise disjoint, there are at most $k$ such sets that intersect $S$; let $J \sub [p]$ comprise the indices of these sets.
    The connected components of $G-S$ can be arranged into two groups $A,B$ so that each contains at most $\frac 2 3 n$ vertices. 
    Observe that when $i \not\in J$ then $R_i$ must be fully contained in either $A$ or $B$.
    
    We guess for each $i \in [p]$ whether $i \in J$ or $R_i \sub A$ or $R_i \sub B$, requiring that $|J| \le k$.
    There are $\le 3^p$ choices to consider, which fits in the claimed running time.
    For each guess, let $A_R$ be the union of these $R_i$ that were assigned to the $A$-side and analogously we define $B_R$.
    We omit the choices in which either (a) some $R_i \cap R_j \ne \emptyset$ 
    are distributed to different sides, or (b) one of the $A,B$ sides does not receive any index, or (c) $\max(|A_R|,|B_R|) > \frac 2 3 n$.
    Then we execute $k$ rounds of Ford-Fulkerson to find a vertex $(A_R,B_R)$-separator of size $\le k - |S_0|$ in $G[C]$, or to learn that it does not exist.
    This takes time $\Oh(k(n+m))$.
    If there is no such separator, we reject this guess.
    If the separator is found, we check if its union with $S_0$ forms the requested balanced separator.

    Consider the groups $A,B$ corresponding to the sought \balsep 2 3.
    We claim that if we guessed correctly the status of each $i \in [p]$ then we will output a $(\frac 2 3 + \eps)$-balanced separator.
    Since $A_R \sub A$, $B_R \sub B$, a vertex $(A_R,B_R)$-separator of size $\le k - |S_0|$ exists in $G[C]$ and it will be detected.
    The guarantees of \Cref{lem:prelim:connected-big-sets} imply that the total size $\sum_{i \in J} |{R}_i|$ is at 
    most $4\lambda|J| + p< \frac {\eps n} 2 + \frac {\eps n} 4$  and the total number of vertices in $C$ unassigned to any ${R}_i$ is at most $2\lambda < \frac {\eps n} 4$. 
    In total this is less than $\eps n$.
    Since $|C| > (\frac 2 3 + \eps) n$ this implies that none of $A_R,B_R$ can be empty.
    Since $A_R \sub A, B_R \sub B$ we have $|A_R|, |B_R| \le \frac 2 3 n$.
    The vertices unassigned to any ${R}_i$ can increase each side by at most $\eps n$ vertices, which finishes the proof.
\end{proof}

\subsection{Excluded apex grid lemma}
\label{sec:appen:apex}

We first clarify the slight differences in naming conventions.
In other sections we use the notion of $k$-near-embeddability from \cite{gorsky2025polynomialboundsgraphminor} which includes both vortices and apices.
In \cite{Grohe03} being {\em almost embeddable} includes vortices but excludes apices.
In the definition in \cite{DujmovicMR17} a graph is {\em strongly $k$-almost-embeddable} if it is $k$-near-embeddable and every apex has edges only to other apices and to vortices.
In particular, every $k$-near-embeddable graph without apices is strongly $k$-almost-embeddable.

\begin{theorem}[{\cite[Theorem 23]{DujmovicMR17}}]
\label{lem:prelim:almost-embed-diam}
    Let $G$ be a strongly $k$-almost-embeddable graph with diameter $d$. Then $\tw(G) \le (4k^2 + 8k + 3)(d + 1)$.
\end{theorem}

Since apex grids have diameter two, it follows that an apex grid of side $\Omega(k^2)$ cannot be strongly $k$-almost-embeddable.
However, this property is not minor-closed so it does not directly follow that a strongly $k$-almost-embeddable graph
cannot contain a large apex grid as a minor.
We prove this fact using an argument by Grohe~\cite{Grohe03}.

\lemApex*
\begin{proof}
    Let $G$ be a $k$-near-embeddable graph without apices and $H$ be a minor of $G$ of diameter $d$.
    To prove the lemma, we will bound $\tw(H)$ in terms of $k$ and $d$.
    
    We decompose $G$ as $G_0 \cup G_1 \cup \dots \cup G_k$ where $G_0$ is embeddable on a surface of Euler genus $\le k$
    and the remaining graphs $G_i$ form the vortices of width $\le k$.
    Let $X_i = V(G_0) \cap V(G_i)$ be the {\em society vertices} for $i \in [k]$ and $X$ denote the union of these sets.

    The graph $H$ can be obtained from $G$ by (1) deleting vertices, (2) deleting edges, (3) contracting edges with at most one endpoint in $X$, (4) contracting edges with both endpoints in $X$.
    The operations (1)-(3) preserve the property of being  $k$-near-embeddable without apices.
    Let $J$ be obtained from $G$ by performing only the operations of type (1)-(3); then $H$ can be obtained from $J$ by contracting some edges with both endpoints in $X$.
    We keep the variables $X, X_i$ to denote the images of these sets after contractions.
    
    Next, let $J^+$ be obtained from $J$ by inserting a vertex $z_i$ adjacent to all $X_i \cap V(J)$, for each $i \in [k]$, whenever $X_i \cap V(J)$ is non-empty.
    Then $J^+$ is strongly $(k+1)$-almost embeddable, according to the definition in \cite{DujmovicMR17}.
    Finally, let $H^+$ be obtained from $J^+$ by contracting the same edges as when obtaining $H$ from $J$, and let $\pi$ be the corresponding contraction model of $H^+$ in $J^+$.
    Observe that $H^+$ can be obtained from $H$ by inserting the vertices $z_i$, which form an independent set in $H^+$.
    It follows that $\diam(H^+) \le \diam(H) + 2 = d+2$.

    It is proven in {\cite[Proposition 11, Formula (4)]{Grohe03}}  that for each $x \in V(H^+)$, $u \in \pi(x)$, and integer $r$, the subgraph of $H^+$ induced by the radius-$r$ neighborhood of $x$ is a minor of the subgraph of $J^+$ induced by the radius-$(r+3k-1)$ neighborhood of $u$.
    By taking any vertex $x \in V(H^+)$ and $r = d+2$ we obtain that $H^+$ is a minor of a subgraph $J'$ of $J^+$ with diameter $\le 2(d+3k+1)$.
    Recall that $J^+$ is strongly $(k+1)$-almost embeddable and this property is closed under taking subgraphs.
    \Cref{lem:prelim:almost-embed-diam} implies that \[\tw(J') \le 2(4(k+1)^2 + 8(k+1) + 3)(d+3k+2).\]
    This upper bound propagates to $\tw(H^+)$ and then to $\tw(H)$.

    To finish the lemma, take $H = \agrid{p}$ for some $p$.
    It has diameter two and treewidth at least $p$ by \Cref{lem:prelim:grid}.
    Hence $p$ can be at most $2(4(k+1)^2 + 8(k+1) + 3)(3k+4)$.
\end{proof}

\subsection{Secret-guessing game}

\subsubsection{Technical overview: continued}
\label{sec:appen:secret:overview}

In this subsection we give more details on the machinery behind the protocols discussed in \Cref{sec:overview:secret}.

Here is an equivalent interpretation of the oracle that ``knows'' a secret set $I \sub [\ell]$ of size at most $k$. 
Instead of a set $S$, the query is given by 
a function $g \colon [\ell] \to \{0,1\}$ and the oracle outputs $g(i)$ for an arbitrarily chosen $i \in I$.
Imagine that we are allowed to ask queries with a larger output range, that is, we provide a  function $g \colon [\ell] \to [q]$ and the oracle outputs $g(i)$ for some $i \in I$.
After asking $s$ queries $g_1,g_2,\dots,g_s$, there must be $i \in I$ that has been chosen by the oracle at least $s/k$ times.
Hence the oracle's answer vector must match the vector $g[i] :=(g_1(i),g_2(i),\dots,g_s(i))$ on at least $s/k$ positions.
If the vectors $(g[j])_{j = 1}^\ell$ have sufficiently large pairwise Hamming distances, then there should be a short list of indices $i \in [\ell]$ for which $g[i]$ is this close to the answer vector. 
A~construction of the functions $g_j$ thus boils down to a construction of an error-correcting code $C$ over a size-$q$ alphabet that is {\em efficiently list decodable} from a fraction of $(1-\frac 1 k)$ errors~\cite{Noga07}.
For this, one can use a Reed-Solomon code with $q = 2^{\Oh(k)} \frac {\log \ell}{\log \log \ell}$ by identifying the elements of $[\ell]$ with polynomials over the field $\mathbb{F}_q$~\cite{razborov2005guessing, guruswami2000list}.

Next, we would like to reduce the output range from $\mathbb{F}_q$ to $\{0,1\}$, as required in our oracle model.
To this end, we use the simple $k$-separating strategy (described in \Cref{sec:overview:secret}) to encode the outputs of functions $g_j$.
This effectively reduces the universe size from $\ell$ to $q$ during decoding.
Specifically, let $u_1,\dots,u_t \colon [q] \to \{0,1\}$ be the functions in the $k$-separating strategy, where $t = 2^{\Oh(k)}\log q$. 
We consider all compositions of the form $u_h \circ g_j \colon [\ell] \to \{0,1\}$ as queries to the oracle.
For each $j \in [s]$ this allows us to retrieve a list of at most $k$ elements from $\mathbb{F}_q$ that contains $g_j(i)$ for some $i \in I$.
We pick a random element from this list and record it on the $j$-th position of a vector $y$.
By the same argument as before, there must be $i \in I$ such that $g[i]$ matches $y$ on at least $s/k^2$ positions in expectation.
So again we can use Reed-Solomon list decoding, albeit with a slightly larger output size~\cite{Noga07}.

This construction reduces the universe size in the   $k$-separating strategy to $q < 2^{\Oh(k)}\cdot {\log \ell}$ and so decoding takes time $2^{\Oh(k)} \cdot (\log \ell)^{\Oh(k)}$.
Razborov's protocol \cite{razborov2005guessing} employs two layers of Reed-Solomon encoding to reduce the universe size twice, down to $2^{\Oh(k)}\log\log \ell$, which makes decoding even faster.
It also combines the strategies in a different way to avoid randomization and the blow-up in the list size.

\subsubsection{Running time analysis}
\label{sec:appen:secret}

We explain the differences between the statement of \Cref{thm:secret} and the statement appearing in~\cite{razborov2005guessing}.

\thmSecret*

First we discuss the output specification. 
The algorithm $\bcal$ in \cite{razborov2005guessing} returns a family $\fcal$ of pairwise intersecting subsets of $[\ell]$, each of size $\le k$, so that one of them is guaranteed to be a subset of $I$.
This implies that each set in $\fcal$ intersects $I$ so we can return any of them.

Now we inspect the running time of the steps performed by the algorithm $\acal$ in \cite{razborov2005guessing} and justify that it works in time $2^{\Oh(k)}\cdot \ell\log^2 \ell \log\log \ell$. 

The algorithm fixes numbers $q,t$ and constructs three families of functions: $\fcal_1$ comprises functions $[\ell] \to [q]$, $\fcal_2$ comprises functions $[q] \to [t]$, and $\fcal_3$ comprises functions $[t] \to \{0,1\}$.
The functions in $\fcal_1,\fcal_2$ are represented implicitly as certain polynomials.
Each triple $(f_1,f_2,f_3) \in \fcal_1 \times \fcal_2 \times \fcal_3$
corresponds to a single query $S = \{i \in [\ell] \mid f_3(f_2(f_1(i))) = 1\}$.
The proof in \cite{razborov2005guessing} estimates the number of such triples as $2^{\Oh(k)}\log \ell$ and states that the coefficients of all considered polynomials, as well as the representations of functions in $\fcal_3$, can be computed in total time $2^{\Oh(k)}\log^{\Oh(1)} \ell$.
It remains to justify that 
each of these functions can be evaluated in time $2^{\Oh(k)}\log \ell \log\log \ell$. 

In the first step, the number $q$ is chosen as a certain prime that satisfies $q \log q \le 2^{\Oh(k)}\log \ell$.
Furthermore, a certain integer $d$ is chosen for which $d < q$ and $q^{d+1}\ge \ell$.
The algorithm uses a Reed-Solomon code $C$ consisting of polynomials over $\mathbb{F}_q$ of degree $\le d$ and identifies $[\ell]$ with a subset of $C$.
The family $\fcal_1$ comprises functions of the form $(g_x)_{x \in \mathbb{F}_q}$ corresponding to evaluations of polynomials from $C$ at a point $x$.
That is, for $x \in \mathbb{F}_q$ and $y \in C$ we have $g_x(y) = y(x)$.
For simplicity, we assume naive multiplication over $\mathbb{F}_q$ in time $\Oh(\log^2 q)$.
Then evaluation of a degree-$d$ polynomial over $\mathbb{F}_q$ takes time $\Oh(d\log^2 q) \le \Oh(q\log^2 q) \le 2^{\Oh(k)}\log \ell \log\log \ell$.

The second step repeats this construction for the universe of size $q$.
So the prime number $t$ satisfies $t \log t \le 2^{\Oh(k)}\log q$, the functions from the family $\fcal_2$ are polynomial evaluations over $\mathbb{F}_t$, and their evaluation time is lower than for $\fcal_1$.

The family $\fcal_3$ in the third step can be chosen as any family with the so-called {\em $k$-separating property}.
In particular, one can use a $(t,2k)$-universal set~\cite{naor1995splitters, Noga07} which has size $2^{\Oh(k)}\log t$ and construction time $2^{\Oh(k)}t\log^\Oc t$.
Each $f \in \fcal_3$ is represented explicitly as a vector of length 
$t \le 2^{\Oh(k)}\log q \le 2^{\Oh(k)}\log\log \ell$.
Then evaluation of $f \in \fcal_3$ takes constant time.

Finally, we remark that the first construction presented in \cite{razborov2005guessing} omits the second step and uses Reed-Solomon encoding only once.
This is sufficient to later decode the answers but for this the algorithm $\bcal$ requires time $2^{\Oh(k^2)}\log^{\Oh(k)} \ell$.
The second step is added to perform decoding on a smaller universe, which suppresses the last factor.

\subsection{AI disclosure}
\label{sec:ai}

We used \texttt{gpt6-astra} in the \texttt{Codex} environment during our research and when preparing this article.
In particular, this tool helped us develop the proof of \Cref{lem:radius:apex-detection}.
The LLM agent has been asked to prove that statement with output size bound $\poly(q,d,\log n)$ and running time bound $n\cdot \poly(q, d,\log n)$ (note the polynomial dependence on $q$).
We provided it upfront with a proof sketch for the case $k=0$ (no apices, see \Cref{sec:overview:apex-free}).
The agent reported failure.
Then we asked for a proof under the assumption $k=1$.
The agent generated a simple algorithm based on an observation which is now \Cref{lem:radius:gluing}.
Next, we asked for a proof under the assumption $k=2$.
The agent responded with a dense self-contained proof based on error-correcting codes.
When asked to provide references, it pointed to the work~\cite{Noga07} which treats the secret-guessing game with two secrets.
This helped us find Razborov's paper~\cite{razborov2005guessing} and develop a full proof of \Cref{lem:radius:apex-detection} with factor $2^{\poly(q)}$ in the running time.

Another proof that was designed with the help of the agent is that of \Cref{lem:prelim:almost-embed-apex-free}.
All the remaining technical ideas originate from the author.
All the proofs in this article have been written down by the author, as well as the non-technical sections.
The agent has also been used to unify notation across the paper, find additional references, detect errors, and prepare figures.
The author takes full responsibility for all the content of this work.

\bibliographystyle{alphaurl}
\bibliography{spd}
\end{document}